\pdfoutput=1
\documentclass[aps,prx,reprint,superscriptaddress,longbibliography,floatfix]{revtex4-2}
\usepackage{amsmath,amssymb,bm,graphicx,booktabs,array,braket}
\usepackage[colorlinks=true,linkcolor=blue,citecolor=blue,urlcolor=blue]{hyperref}

\newcommand{\Tr}{\operatorname{Tr}}
\newcommand{\norm}[1]{\lVert #1\rVert}

\begin{document}
\title{Gauged optimization of locally purified density operators}
\date{\today}

\begin{abstract}
Classical simulation of open quantum systems requires compressing mixed-state representations.
Locally purified density operators (LPDOs) keep these representations positive by introducing auxiliary degrees of freedom, but require compression methods adapted to this structure.
We introduce gauged optimization of locally purified density operators (GOLDEN), which compresses LPDOs by jointly optimizing the purification and its auxiliary gauge.
We apply GOLDEN to noisy quantum circuits and dissipative cooling, where it outperforms existing LPDO compression methods and direct matrix-product-operator evolution.
These gains are achieved at small auxiliary dimensions while preserving positivity throughout.
This method enables us to explicitly simulate the system--bath dynamics of Gibbs state preparation in a nonintegrable chain, providing classical benchmarks for experimental implementations of quantum state preparation.
\end{abstract}
\author{Yilun Yang}
\affiliation{Department of Mathematics, University of California, Berkeley, California 94720, USA}
\author{Runze Chi}
\affiliation{Division of Chemistry and Chemical Engineering, California Institute of Technology, Pasadena, California 91125, USA}
\affiliation{Marcus Center for Theoretical Chemistry, California Institute of Technology, Pasadena, California 91125, USA}
\author{Hao-En Li}
\affiliation{Department of Mathematics, University of California, Berkeley, California 94720, USA}
\author{Lin Lin}
\affiliation{Department of Computing and Mathematical Sciences, California Institute of Technology, Pasadena, CA 91125, USA}
\affiliation{Department of Mathematics, University of California, Berkeley, California 94720, USA}
\affiliation{Applied Mathematics and Computational Research Division, Lawrence Berkeley National Laboratory, Berkeley, CA 94720, USA}

\maketitle
\setcounter{secnumdepth}{3}

\section{Introduction}
\label{sec:introduction}

Engineered dissipation offers a route to preparing correlated states on quantum devices~\cite{harrington2022engineered}, including ground~\cite{verstraete2009dissipation,kraus2008preparation,diehl2008reservoir,polla2021cooling,AlcaldePuente2024AncillaResetting,ding2024singleancilla,marti2025cooling,lloyd2025cooling,zhan2026rapid,molpeceres2025cooling,ding2026systembath,molpeceres2026cooling,ding2026sublinear} and Gibbs states~\cite{terhal2000equilibration,temme2011metropolis,kastoryano2016gibbs,metcalf2022qmcmc,chen2025thermal,chen2023gibbs,ding2025gibbs,rouze2026gibbs,hahn2026localdriving,ding2026systembath,ding2026sublinear}. Dissipative quantum algorithms have been demonstrated on a range of experimental platforms~\cite{krauter2011entanglement,barreiro2011open,shankar2013autonomous,lin2013dissipative,ma2019mott,cole2022dissipative,mi2024dissipation}. These protocols combine coherent dynamics with irreversible operations, often implemented by coupling the system to auxiliary degrees of freedom that are subsequently discarded or reset~\cite{KarevskiPlatini2009RepeatedInteractions,Purkayastha2021PeriodicallyRefreshedBaths,ciccarello2022collisions,ding2024hamiltonian}. Their intermediate states are generally mixed, even when the target state is pure. Assessing their performance through classical simulations therefore requires capturing both many-body correlations and statistical mixtures. Developing reliable methods for these simulations in large systems beyond the reach of exact diagonalization calculations remains challenging for strongly correlated systems~\cite{daley2014trajectories,jaschke2019open,weimer2021open}.

Tensor networks provide a systematic framework to simulate quantum many-body systems~\cite{perezgarcia2007mps,verstraete2008advphys,schollwock2011dmrg,paeckel2019time,cirac2021mps}. Matrix-product operators (MPOs), for example, represent thermal states of local Hamiltonians efficiently~\cite{hastings2006locally,pirvu2010mpo,znidaric2008thermal} and are widely used to evolve density matrices under dissipative dynamics~\cite{verstraete2004mpdo,zwolak2004mixed,cui2015variational}. Direct MPO simulation of density matrices in dissipative dynamics, however, need not preserve positivity and can potentially produce unphysical states~\cite{kliesch2014npHard}. Locally purified density operators (LPDOs) avoid this problem by representing a density matrix as $\rho=AA^\dagger$, where the purification $A$ is a tensor network carrying a physical and an auxiliary, or Kraus, index at each site~\cite{verstraete2004mpdo,feiguin2005thermal,delascuevas2013purifications,werner2016positive,delascuevas2020mixed}. Positivity then holds by construction. LPDOs have been applied to noisy quantum circuits~\cite{cheng2021noisy,guo2024lpdo,muller2024compression} and open many-body systems~\cite{werner2016positive,godinez2025riemannian,jamadagni2025gauge}, but in practice their accuracy is limited by how the purification is compressed~\cite{hauschild2018purifications,muller2024compression,jamadagni2026pruning}.

\begin{figure*}[t]
 \centering
 \includegraphics[width=\textwidth]{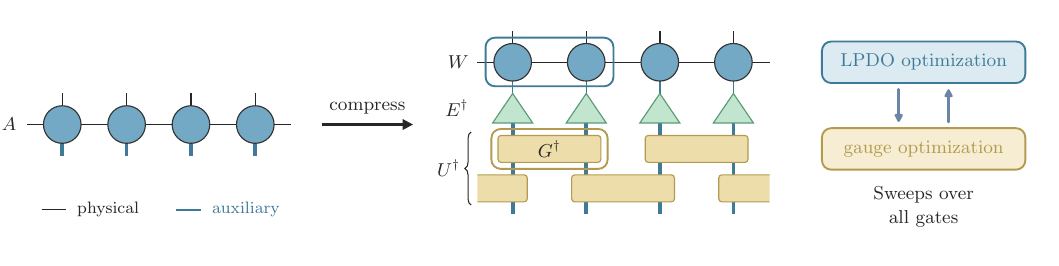}
 \caption{LPDO compression through auxiliary gauge optimization with $A\approx WE^\dagger U^\dagger$. With the embeddings $E$ fixed, we sweep over the gates of the auxiliary unitary $U$ (yellow) and update each gate together with the pair of compressed-purification tensors $W$ (blue) on the same two sites. Physical legs are gray and auxiliary legs blue. Thick and thin blue legs denote the target and compressed auxiliary spaces, respectively.}
 \label{fig:algorithm}
\end{figure*}

During dissipative dynamics, applying gates and channels can enlarge the spatial bonds and auxiliary dimensions of an LPDO. The dimensions needed for an accurate representation depend on a gauge choice, since any isometry acting on the Kraus indices leaves the density matrix unchanged. While compressing Kraus spaces through local singular value decompositions (SVDs)~\cite{werner2016positive,cheng2021noisy,guo2024lpdo} is a natural approach, it cannot fully exploit this freedom to jointly transform auxiliary indices across different sites.
Local disentanglers exploit this freedom on neighboring sites~\cite{hauschild2018purifications,muller2024compression,jamadagni2026pruning},
but they are optimized to reduce bondwise entanglement rather than a global purification residual.

We introduce gauged optimization of locally purified density operators (GOLDEN), a compression method that jointly optimizes the purification and an auxiliary isometry against a global target purification. We factor this isometry into local embeddings of the compressed Kraus space into the target one, followed by a unitary on that space, which we represent by a matrix-product unitary (MPU) circuit~\cite{cirac2017mpu,sahinoglu2018mpu,farrelly2020qca}. The embedding allows a smaller compressed auxiliary dimension, while the circuit optimizes the auxiliary gauge. We alternate updates of the LPDO tensors and auxiliary gates to minimize a global Frobenius-norm purification residual.
For normalized purifications, the residual upper bounds the trace distance between the density matrices~\cite{werner2016positive}.

The rest of the manuscript is organized as follows. Section~\ref{sec:compression-method} presents the LPDO compression method. In Sec.~\ref{sec:applications}, we apply it to simulate noisy quantum circuits, as well as recently developed system--bath interacting quantum algorithms for cooling and Gibbs sampling. Benchmarks against previous LPDO compression methods and other tensor-network approaches show that auxiliary gauge optimization improves accuracy at small auxiliary dimensions. Finally, Sec.~\ref{sec:conclusion} summarizes the findings and discusses possible extensions and applications.
\section{Gauged optimization of LPDOs}
\label{sec:compression-method}
\label{sec:error-criterion}

For a chain of $L$ sites with local physical dimension $d$, an LPDO represents the density operator as $\rho(A)=AA^\dagger$, where the purification operator $A$ is an MPO with one physical and one auxiliary leg per site~\cite{verstraete2004mpdo,werner2016positive}. This factorization guarantees positivity, and normalization in the Frobenius norm, $\norm A_F=1$, ensures unit trace. Figure~\ref{fig:algorithm} illustrates the tensor-network structure.

The purification is not unique. For any auxiliary isometry $V$, which satisfies $V^\dagger V=I$ and may enlarge the auxiliary dimension, $AV^\dagger$ represents the same density matrix, since $(AV^\dagger)(AV^\dagger)^\dagger=AA^\dagger$. This gauge freedom can change the spatial entanglement of $A$ and hence the bond dimensions needed for an accurate representation~\cite{hauschild2018purifications,guo2024lpdo,jamadagni2025gauge}. Optimizing the auxiliary gauge can therefore make the purification easier to compress while preserving the physical state.

\subsection{Compression of auxiliary legs}
\label{sec:polar-compression}

Let $A$ be a normalized target purification with auxiliary dimension $\widetilde K$ per site. We seek a purification $W$ with a smaller auxiliary dimension $K$ and an isometry $V$ such that $A\approx WV^\dagger$. The normalized purification residual bounds the physical trace distance~\cite{werner2016positive},
\begin{equation}
 \norm{A-\widehat WV^\dagger}_F
 \ge\tfrac12\norm{\rho(A)-\rho(W)}_1,
 \label{eq:trace-purification-bound}
\end{equation}
where $\widehat W=W/\norm{W}_F$ and the density matrices are $\rho(A)=AA^\dagger$ and $\rho(W)=\widehat W\widehat W^\dagger$, both with unit trace. This bound is independent of system size and does not require constructing the full density matrices (Appendix~\ref{app:global-mpu}). We use $\norm{\cdot}_F$ and $\norm{\cdot}_1$ for the Frobenius and trace norms, respectively.

To avoid optimizing over the exponentially large auxiliary space, we restrict $V$ to a tensor-network ansatz~\cite{hauru2021riemannian,styliaris2025mpu,godinez2025riemannian}. We factor $V=UE$, where $E=\bigotimes_i E_i$ embeds each $K$-dimensional auxiliary space into the $\widetilde K$-dimensional target space and $U$ is a unitary on the target space (Fig.~\ref{fig:algorithm}). We represent $U$ by an MPU circuit of $h$ periods, each covering every nearest-neighbor bond once in a fixed order, either sequentially, with alternate periods sweeping left to right and right to left, or in a brick-wall layout of odd and even bonds, and keep $E$ fixed after initialization. In the simple initialization, the isometries $E_i$ are given by SVDs of the local auxiliary degrees of freedom, and all gates of $U$ start at the identity. Alternatively, local disentangling can supply the initial embeddings and gates, which helps in some applications~\cite{hauschild2018purifications,muller2024compression,jamadagni2026pruning} (Sec.~\ref{sec:local-channels} and Appendix~\ref{app:local-disentangling}). From either start, we jointly optimize $W$ and $U$ by minimizing
\begin{equation}
 \begin{aligned}
 \Phi(W,U)&=\norm{A-WE^\dagger U^\dagger}_F^2\\
 &=\norm{A}_F^2+\norm{W}_F^2-2\operatorname{Re}O,\\[2pt]
 O&=\Tr\left(A^\dagger WE^\dagger U^\dagger\right).
 \end{aligned}
 \label{eq:global-isometry-cost}
\end{equation}
For normalized $W$, the minimum over all auxiliary isometries is the squared Bures distance~\cite{hauru2018uhlmann}.

We sweep and update $W$ and $U$. A sweep visits the gates of $U$ in circuit order and pairs each gate $G_j$ with the two $W$ tensors on the sites it acts on. At each visit, we first refit this LPDO pair by a two-site least-squares update with $U$ fixed.
With $W$ and all other gates fixed, the overlap is linear in $G_j^\dagger$, with $O=\Tr(G_j^\dagger \Gamma_j)$. The gate environment $\Gamma_j$ is obtained by contracting all other tensors in the overlap. Its SVD gives the unitary polar proposal~\cite{higham1986polar,evenbly2009algorithms},
\begin{equation}
 \Gamma_j=X_j\Sigma_jY_j^\dagger,
 \quad G_j^\star=X_jY_j^\dagger,
 \label{eq:mpu-gate-environment}
\end{equation}
which maximizes $\operatorname{Re}O$ while preserving unitarity (see Fig.~\ref{fig:algorithm}). We also try overrelaxed proposals $G_j^{(\lambda)}$~\cite{oseledets2023overrelaxation} with relaxation parameters $\lambda=1.5$ and $2$, each projected back to a unitary with a refitted LPDO pair. After comparing these trials with the current gate, we update $G_j$ and the pair to the one with the smallest residual (see Appendix~\ref{app:local-updates} for details).

\begin{table*}[tbh]
  \centering
  \caption{Compression objectives and cost bounds of different LPDO optimization methods. $(D,K)$ are bond dimensions for the spatial virtual indices and Kraus indices, respectively. $A^{[i]}$ and $W^{[i]}$ are the site tensors of the target and compressed LPDOs, and $\Theta_i=G_iA^{[i]}A^{[i+1]}$ is the normalized two-site pair with the disentangling gate $G_i$ on its auxiliary legs (Appendix~\ref{app:local-disentangling}). $h$ counts MPU periods, each covering every nearest-neighbor bond once. Only the leading terms for $D,L\gg K$ are shown. See Appendix~\ref{app:computational-cost} for details. }
  \begingroup
  \normalsize
  \setlength{\tabcolsep}{3pt}
  \renewcommand{\arraystretch}{1.35}
  \begin{tabular*}{\textwidth}{@{\extracolsep{\fill}}llll@{}}
    \toprule
    Compression strategy & Target / error control & Computational cost & Peak memory \\
    \midrule
    Local SVD~\cite{werner2016positive,cheng2021noisy,guo2024lpdo} & $\norm{A^{[i]}-W^{[i]}}_F$ & $\mathcal O(LD^3K)$ & $\mathcal O(LD^2K)$ \\
    Two-site entropy disentangling~\cite{hauschild2018purifications,muller2024compression,jamadagni2026pruning} & $S_2\left(\Tr_{i+1}|\Theta_i\rangle\langle\Theta_i|\right)$ & $\mathcal O(LD^3K^3)$ & $\mathcal O(LD^2K)$ \\
    Global density matrix~\cite{guo2024lpdo} & $\norm{\rho(A)-\rho(W)}_F$ & $\mathcal O(LD^6)$ & $\mathcal O(LD^4)$ \\
    GOLDEN with $h$ periods (this work) &
      $\norm{A- WV^\dagger}_F$ &
      $\mathcal O(LD^3K^{2h+2})$ &
      $\mathcal O(LD^2K^{2h})$ \\
    \addlinespace[3pt]
    \bottomrule
  \end{tabular*}
  \endgroup
  \label{tab:compression-complexity}
\end{table*}

\subsection{Relation to previous LPDO compression methods}
\label{sec:previous-compression}
Table~\ref{tab:compression-complexity} compares the objectives and costs of LPDO compression schemes, derived in Appendix~\ref{app:computational-cost}. Local SVD methods project spatial and auxiliary indices onto dominant singular subspaces, either sequentially~\cite{cheng2021noisy} or simultaneously from the canonical form of the untruncated LPDO~\cite{werner2016positive,guo2024lpdo}, leaving auxiliary transformations between sites unoptimized. Local two-site disentanglers optimize auxiliary gauges before truncation by reducing purification R\'enyi entanglement~\cite{hauschild2018purifications,muller2024compression,jamadagni2026pruning}. Our method instead fits the LPDO and its auxiliary gauge jointly to the fixed full-chain target. Local disentangling can serve as an initialization for this fit, which helps when dissipation removes spatial entanglement (Sec.~\ref{sec:local-channels}).

Other approaches minimize Frobenius residuals at the density-matrix or channel level, for example by fitting an LPDO to an MPO~\cite{guo2024lpdo} or by composing local trace-preserving channels through Riemannian optimization of isometric tensors~\cite{hauru2021riemannian,godinez2025riemannian} to approximate Lindblad evolution. For $\Delta\rho=\rho(A)-\rho(W)$, however, the bound $\tfrac12\norm{\Delta\rho}_1\le\tfrac12\sqrt{\operatorname{rank}(\Delta\rho)}\norm{\Delta\rho}_F$ carries a rank factor that can scale as $d^{L/2}$, whereas the purification residual gives a bound with no system-size-dependent prefactor [Eq.~\eqref{eq:trace-purification-bound}].
\section{Applications}
\label{sec:applications}
\subsection{Noisy quantum channels}
\label{sec:local-channels}

\begin{figure}[!tb]
 \centering
 \includegraphics[width=\columnwidth]{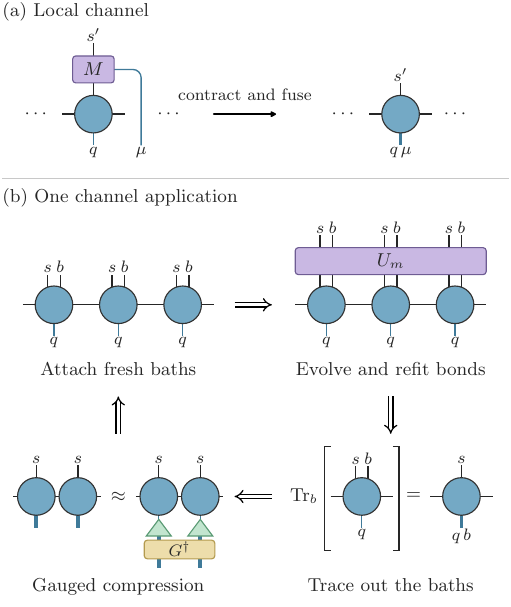}
 \caption{LPDO operations. The blue legs represent auxiliary indices $q$, while $s$ and $b$ denote system and bath degrees of freedom, respectively. (a) Applying a local Kraus tensor $M$ and fusing its Kraus leg $\mu$ with $q$ enlarges the auxiliary dimension from $K_i$ to $rK_i$, where $r$ is the number of Kraus operators in the local channel. (b) In one channel application, we attach fresh baths, evolve under the unitaries $U_m$ (purple) while compressing the spatial bonds, and trace out the baths by folding their physical legs $b$ into the auxiliary legs $q$. The auxiliary and bond dimensions are then compressed by the gauged fit of Fig.~\ref{fig:algorithm}, shown here for two sites with embeddings $E^\dagger$ (green) and a gate $G^\dagger$ (yellow) (Sec.~\ref{sec:cooling}).}
 \label{fig:lpdo-operations}
\end{figure}

\begin{figure}[!t]
 \centering
 \includegraphics[width=\columnwidth]{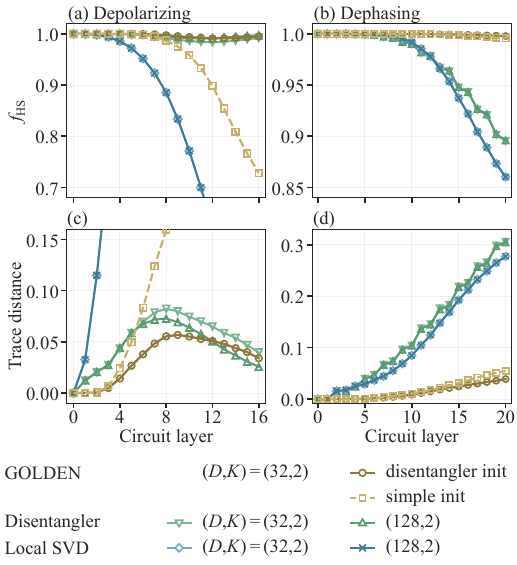}
 \caption{Noisy-channel benchmarks at $L=8$ for (a,c) a depolarizing circuit and (b,d) coherent XXZ dynamics with dephasing, both at $p=0.05$. The top and bottom rows show the pseudo-fidelity $f_{\rm HS}$ and the full-state trace distance to exact evolution of the same channel sequence, respectively. Gold denotes GOLDEN with $h=2$, from simple (dashed) or local-disentangler (solid) initializations. Green denotes the local disentangler with 16 sweeps. Blue denotes local SVD~\cite{guo2024lpdo}.}
 \label{fig:noisy-channels}
\end{figure}

Local quantum channels describe both circuit noise and engineered dissipation, and they act directly on an LPDO without constructing its density matrix. For an on-site channel with $r$ Kraus operators,
\begin{equation}
 \mathcal E_i(\rho)=\sum_{\mu=1}^{r}M_{i,\mu}\rho M_{i,\mu}^\dagger,
 \quad \sum_{\mu=1}^{r}M_{i,\mu}^\dagger M_{i,\mu}=I,
 \label{eq:local-channel}
\end{equation}
we contract each $M_{i,\mu}$ with the physical index of the input purification $A_{\rm in}$ and fuse the Kraus label $\mu$ with the auxiliary index $q_i$ into a single auxiliary index, which enlarges $K_i$ to $rK_i$ exactly [Fig.~\ref{fig:lpdo-operations}(a)]. Coherent gates, in contrast, only enlarge spatial bonds. After each layer of gates and channels, the resulting target $A$ is compressed to $(D,K)$ by the gauged fit of Sec.~\ref{sec:polar-compression}. We test two noise models at $L=8$ against exact evolution of the same channel sequence (Fig.~\ref{fig:noisy-channels}), using the pseudo-fidelity
\begin{equation}
 f_{\rm HS}=\frac{\Tr[\rho_{\rm exact}\rho(W)]}
 {\sqrt{\Tr(\rho_{\rm exact}^2)\Tr[\rho(W)^2]}}
 \label{eq:hs-fidelity}
\end{equation}
and the full-state trace distance $\tfrac12\norm{\rho(W)-\rho_{\rm exact}}_1$, where $\rho(W)$ is the normalized compressed state.

The first model is the depolarizing-circuit benchmark of \citet{muller2024compression}. Starting from $\ket{0}^{\otimes L}$, each layer first applies independent single-qubit rotations
\begin{equation}
 \begin{aligned}
 R&=\cos\vartheta\,I+\mathrm{i}\sin\vartheta\,\boldsymbol n\cdot\boldsymbol\sigma,\\
 \boldsymbol n&=(\sin\theta\cos\phi,\sin\theta\sin\phi,\cos\theta),
 \end{aligned}
 \label{eq:random-rotation}
\end{equation}
with $\boldsymbol\sigma=(X,Y,Z)$ and $\vartheta,\theta,\phi$ drawn uniformly from $[0,2\pi)$, then an alternating row of nearest-neighbor \textsc{cnot} or \textsc{cz} gates chosen with equal probability, and finally the depolarizing channel
\begin{equation}
 \mathcal D_{p,i}(\rho)=(1-p)\rho+p\,\frac{I_i}{2}\otimes\Tr_i\rho
 \label{eq:depolarizing}
\end{equation}
with $p=0.05$ on every site. We compare GOLDEN at $(D,K)=(32,2)$ with local Kraus SVD~\cite{guo2024lpdo} and with iterative purification disentangling (IPD)~\cite{hauschild2018purifications,muller2024compression} (Appendix~\ref{app:local-disentangling}) with 16 sweeps, both at $(D,K)=(32,2)$ and $(128,2)$. GOLDEN uses $h=2$ MPU periods and starts either from identity gates in a brick-wall layout (simple initialization) or from two IPD sweeps, which give two sequential periods (Appendix~\ref{app:local-disentangling}).

A small auxiliary dimension need not limit accuracy, since $A=\sqrt\rho$ has auxiliary dimension $d$ per site~\cite{verstraete2004mpdo}. Local SVD truncation, however, does not find such a compact purification, and GOLDEN from the simple initialization improves on it only moderately. Depolarizing noise, however, drives the state toward the maximally mixed state, which has no spatial entanglement. IPD therefore supplies a good starting gauge. From this start with $h=2$, GOLDEN at $(32,2)$ reaches lower trace distances than IPD alone with up to 16 sweeps. The two become comparable only at late layers, as the state approaches the maximally mixed state.

The second model adds local dephasing to coherent dynamics. Starting from the N\'eel state $\ket{1010\cdots}$, we apply Trotterized dynamics of the open XXZ chain
\begin{equation}
 H_{\rm XXZ}=\sum_{i=1}^{L-1}\left[J(X_iX_{i+1}+Y_iY_{i+1})+J_zZ_iZ_{i+1}\right],
 \label{eq:xxz}
\end{equation}
with $(J,J_z)=(0.5,0.7)$ and time step $0.2$, and the dephasing channel
\begin{equation}
 \mathcal Z_{p,i}(\rho)=(1-p)\rho+pZ_i\rho Z_i
 \label{eq:dephasing}
\end{equation}
to every site after each row of gates. Dephasing destroys coherences in the $Z$ basis but not correlations between populations. Unlike depolarizing noise, it therefore does not drive the state toward a product state. Over 20 layers at $p=0.05$ [Fig.~\ref{fig:noisy-channels}(b,d)], local SVD and IPD fail to keep the trace distance small, with errors that barely change as the bond dimension increases. GOLDEN gives much smaller errors at $(D,K)=(32,2)$, with similar results for both initializations, which here both use two sequential periods.

\subsection{System--bath interactions}
\label{sec:cooling}

Repeated interactions with fresh auxiliary degrees of freedom implement engineered dissipation~\cite{verstraete2009dissipation} as a sequence of quantum channels~\cite{KarevskiPlatini2009RepeatedInteractions,Purkayastha2021PeriodicallyRefreshedBaths,ciccarello2022collisions,AlcaldePuente2024AncillaResetting}. Such protocols can prepare ground states and Gibbs states of many-body Hamiltonians~\cite{ding2024singleancilla,ding2025gibbs,lloyd2025cooling,molpeceres2025cooling,ding2026systembath} and steer systems toward prescribed target states~\cite{barreiro2011open,roy2020steering}.

System--bath evolution, followed by a bath reset, defines the channel
\begin{equation}
 \mathcal E_{U_{\rm tot}}(\rho)=\Tr_B\!\left[
 U_{\rm tot}\bigl(\rho\otimes\rho_B\bigr)U_{\rm tot}^\dagger\right],
 \label{eq:channel}
\end{equation}
where $\rho_B=\bigotimes_i\rho_{B_i}$ is the fresh product state of the bath register $B$, and $U_{\rm tot}=\mathcal T\exp[-\mathrm{i}\int_{t_i}^{t_f}H_{\rm tot}(t)\,dt]$ is the joint propagator over the interaction window, distinct from the auxiliary circuit $U$. Its LPDO implementation for one channel application is shown in Fig.~\ref{fig:lpdo-operations}(b).

Given an initial system LPDO $A_{\rm in}$, a joint system--bath purification $A$ can be obtained by attaching the bath purifications through local tensor products. Suppressing spatial bond indices in the following local formula, this gives
\begin{equation}
 A^{[i]}
 =(A_{\rm in})^{[i]} \otimes
 \bigl(\sqrt{\rho_{B_i}}\bigr).
\end{equation}
For a pure bath state $\ket{0}\bra{0}$, the bath purification index is trivial, and thus the auxiliary dimension of $A$ is the same as that of $A_{\rm in}$.

We Trotterize $U_{\rm tot}$ on the physical indices and refit the spatial bonds after each step by variationally fitting an MPO applied to a matrix-product state (MPS)~\cite{paeckel2019time}. Tracing out the baths enlarges the LPDO auxiliary spaces by folding in the bath physical indices. The resulting target $A$ is compressed as in Sec.~\ref{sec:polar-compression}.

\subsubsection{Dissipative cooling}
\label{sec:free-fermion-cooling}

System--bath cooling algorithms lower the energy by repeatedly transferring excitations and entropy to resettable baths~\cite{marti2025cooling,lloyd2025cooling,molpeceres2025cooling,ding2026systembath,molpeceres2026cooling}. Each channel application evolves under $H_{\rm tot}(t)=H_S+H_B+H_{SB}(t)$ and resets the baths to the vacuum, $\rho_B=\ket{0}\bra{0}$, as in Eq.~\eqref{eq:channel}. In frequency-filtered implementations, the time dependence of $H_{SB}(t)$ selects energy-lowering transitions and suppresses heating~\cite{ding2024singleancilla,ding2026systembath}. We take $H_S$ to describe spinless fermions $\hat c_i$,
\begin{equation}
 \begin{aligned}
 H_S=\sum_{i=1}^{L-1}\Bigl[&2J\bigl(\hat c_i^\dagger\hat c_{i+1}+\mathrm{h.c.}\bigr) +J_z(2\hat n_i-1)(2\hat n_{i+1}-1)\Bigr],
 \end{aligned}
 \label{eq:fermionic-xxz}
\end{equation}
where $\hat n_i=\hat c_i^\dagger\hat c_i$ and $J=1$. The fermions have hopping $2J$ and density interaction $4J_z$, and are free at $J_z=0$. Under the Jordan--Wigner transformation, Eq.~\eqref{eq:fermionic-xxz} maps to the XXZ chain of Eq.~\eqref{eq:xxz}. Each system mode couples to a vacuum bath fermion $\hat d_i$,
\begin{equation}
 H_{SB}(t)=\alpha\sum_i\left[g(t)\,\hat d_i^\dagger\bigl(\hat c_i+\hat c_i^\dagger\bigr)+\mathrm{h.c.}\right],
 \label{eq:fermionic-majorana-bath}
\end{equation}
with $H_B=0$, $\alpha=1$, and the filter function of Ref.~\cite{ding2024singleancilla},
\begin{equation}
 g(t)=\frac{e^{-\Delta_a^2t^2/4+\mathrm{i}at}
              -e^{-\Delta_b^2t^2/4+\mathrm{i}bt}}{2\pi\mathrm{i}t},
 \label{eq:filter}
\end{equation}
 cut off outside $[-t_{\max},t_{\max}]$. We choose $(a,b,\Delta_a,\Delta_b)=(5,0.25,1,0.125)$, $t_{\max}=2$, and a Trotter step of $0.05$. We simulate the fermions directly with fermionic tensor networks~\cite{corboz2009fermionic,barthel2009fermionic,bultinck2017fermionic}. The physical and auxiliary legs of the LPDOs carry fermionic modes, and tracing out the baths is the fermionic partial trace~\cite{szalay2021fermionic}. We use $K=2$, which corresponds to one purifying fermionic mode per site. Starting from the Fock state $\ket{1010\cdots}$, with every other mode occupied, each paired cooling round applies the two channels $\mathcal E_{U_{\rm tot}^\dagger}\circ\mathcal E_{U_{\rm tot}}$ with fresh vacuum baths. The intermediate reset prevents the two channels from canceling, and the pairing helps cancel the bath-induced Lamb shift~\cite{ding2026systembath}. The LPDO compressor starts from two IPD sweeps (Appendix~\ref{app:local-disentangling}) and refines the resulting two-period sequential MPU circuit with at most 200 sweeps over all gates (Appendix~\ref{app:local-updates}).

\begin{figure}[!tb]
 \centering
 \includegraphics[width=\columnwidth]{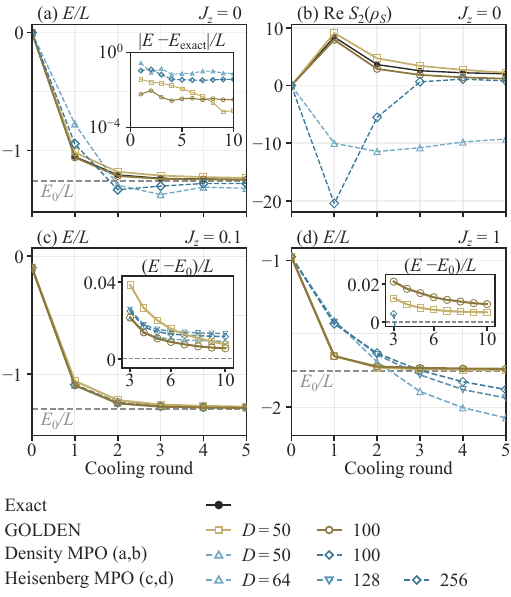}
 \caption{Cooling at $L=40$ from $\ket{1010\cdots}$. GOLDEN LPDOs (gold) use $K=2$, and bond dimensions $D$ are indicated in the legend. (a) Free-fermion energy density at $J_z=0$, comparing LPDOs with density-MPO evolution (blue) and an exact Gaussian reference (black) using identical Trotter factors. The inset shows $|E-E_{\rm exact}|/L$ over ten cooling rounds, where $E_{\rm exact}$ is the energy of the exact reference at the same round. (b) Real part of the system R\'enyi-2 entropy in bits for the same evolutions. (c,d) Energy density at $J_z=0.1$ and $1$, respectively, comparing LPDOs with Heisenberg-picture MPO evolution (blue). Insets show $(E-E_0)/L$ for cooling rounds 3--10. Main panels show the first five cooling rounds. Gray dashed lines indicate the ground-state energy density $E_0/L$.}
 \label{fig:cooling}
\end{figure}

At $J_z=0$, quadratic evolution and vacuum resets preserve fermionic Gaussianity, so Majorana-covariance evolution with the same Trotter factors provides an exact reference~\cite{bravyi2005gaussian,bravyi2012dissipative,campbell2015majorana,swingle2019recovery}. Figure~\ref{fig:cooling}(a,b) compares LPDOs at $(D,K)=(50,2)$ and $(100,2)$ with density MPOs at the same bond dimensions. At equal $D$, the $K=2$ LPDO uses half as many bulk tensor parameters and still achieves better energy accuracy. The density MPO captures the energy approximately but violates positivity of the state. Its system R\'enyi-2 entropy
\begin{equation}
    S_2(\rho_S)=-\log_2\Tr(\rho_S^2)
\end{equation} develops negative real parts from the first channel. The LPDO entropy instead resolves the initial growth of mixedness and its subsequent reduction.

Interactions break Gaussianity, so for $J_z\neq0$ we compare energies with a Heisenberg-picture MPO calculation using successive deterministic compression (SDC)~\cite{gray2018quimb,milbradt2026sdc}. It evolves the observable $\hat O$, starting from $H_S$, and traces out the fresh baths after each channel, $\Tr_B[(I_S\otimes\ket{0}\bra{0}_B)\hat O]\rightarrow\hat O$. Finally, the energy is the expectation value of the resulting operator in the initial state $\ket{1010\cdots}$. The two agree closely at $J_z=0.1$, but at $J_z=1$ the MPO energies fall below the ground-state energy from the density-matrix renormalization group~\cite{white1992dmrg} even as $D$ increases, indicating large truncation errors [Fig.~\ref{fig:cooling}(c,d)]. The LPDO energies remain above $E_0$ at both interaction strengths, consistent with positivity being preserved by construction. At the free-fermion point, quadratic observables evolve within a closed operator space, which favors the Heisenberg-picture MPO at small $J_z$, whereas stronger interactions generate higher-order operators that are harder to compress. LPDO positivity does not rely on this limit.

\subsubsection{Gibbs sampling}
\label{sec:gibbs}

Quantum Gibbs preparation can be formulated through dissipative dynamics satisfying detailed balance~\cite{chen2023gibbs}, with rapid mixing in certain regimes~\cite{rouze2026gibbs}. We consider a parallel-bath extension of the thermal-reset protocol of Ref.~\cite{ding2026systembath}, targeting $\rho_\beta=e^{-\beta H_S}/\Tr(e^{-\beta H_S})$ at $\beta=1$ for the nonintegrable mixed-field Ising chain~\cite{banuls2011thermalization}
\begin{equation}
 H_S=\sum_{i=1}^{L-1}Z_iZ_{i+1}+1.05\sum_{i=1}^{L}X_i
                         +0.5\sum_{i=1}^{L}Z_i,
 \label{eq:gibbs-model}
\end{equation}
starting from $\rho_0=I/2^L$ at $L=40$. In each round, which is one channel application, every site $i$ couples to a fresh bath qubit $B_i$ prepared in the thermal state $\rho_{B_i}\propto e^{-\beta H_{B_i}}$ of $H_{B_i}=-\omega_iZ_{B_i}/2$, under
\begin{equation}
 \begin{aligned}
 H_{\rm tot}(t)&=H_S+\sum_{i=1}^{L}\left[H_{B_i}+\alpha f(t)P_iX_{B_i}\right],\\
 f(t)&=\frac{e^{-t^2/(4\sigma^2)}}{(2\pi)^{1/4}\sqrt{\sigma}},
 \end{aligned}
 \label{eq:gibbs-collision}
\end{equation}
for $t\in[-t_{\max},t_{\max}]$ with $t_{\max}=2$ and $\sigma=t_{\max}/3$. The coupling $P_i\in\{X_i,Y_i,Z_i\}$ and frequency $\omega_i\in[0,8]$ are drawn uniformly and independently for each site and round. We use $\alpha\in\{0.25,0.5,1\}$, $(D,K)=(100,4)$, and a Trotter step of $0.025$. To implement auxiliary backward evolution for thermal purifications~\cite{karrasch2012disentangler,barthel2013thermal}, we apply $U_m^*$ to the auxiliary reference qubits alongside each physical gate $U_m$, $A\mapsto U_mAU_m^\dagger$, where identities on the spectator auxiliary factors are implicit. The auxiliary $U_m^*$ leaves $\rho(A)$ unchanged and cancels exactly for the identity purification, avoiding spurious spatial entanglement. The choice $K=4$ reflects two requirements. One auxiliary qubit per site remains the reference qubit on which $U_m^*$ acts, and a second qubit accommodates the extra Kraus dimension introduced by the mixed thermal baths. Compression uses simple initialization and one brick-wall MPU period ($h=1$). Instead of the paired gate and LPDO updates of Sec.~\ref{sec:polar-compression}, we use an alternating schedule. Each sweep first updates all gates by polar steps at fixed $W$, without overrelaxation, and then refits $W$ by one pass of two-site updates.

\begin{figure}[!tb]
 \centering
 \includegraphics[width=\columnwidth]{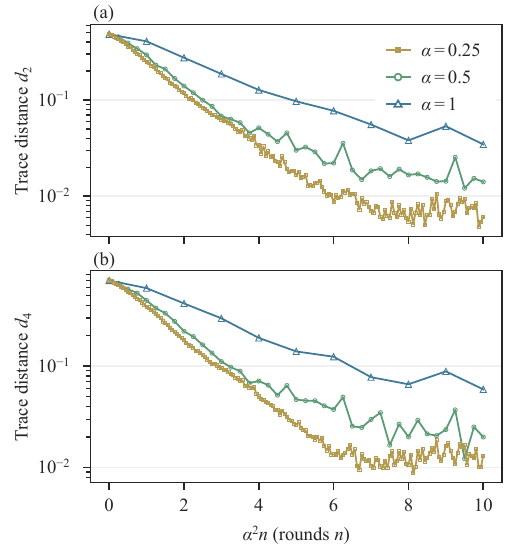}
 \caption{Parallel-bath Gibbs preparation using GOLDEN with simple initialization and one MPU period ($h=1$), for couplings $\alpha=0.25$ (gold), $0.5$ (green), and $1$ (blue). At each round $n$, (a) shows $d_2$, the largest trace distance to the thermal reference among all adjacent two-site blocks, and (b) shows $d_4$, the largest among the left, central, and right four-site blocks [Eq.~\eqref{eq:gibbs-local-distance}]. Both are plotted against $\alpha^2n$.}
 \label{fig:gibbs-preparation}
\end{figure}

We quantify the local error by
\begin{equation}
 d_\ell(n)=\max_{R\in\mathcal R_\ell}
       \frac12\norm{\rho_R(n)-\rho_{\beta,R}}_1,
 \label{eq:gibbs-local-distance}
\end{equation}
where $n$ counts completed rounds, $\mathcal R_2$ contains all adjacent two-site blocks, and $\mathcal R_4$ contains the left, central, and right four-site blocks. We obtain the thermal reference by evolving a thermal purification~\cite{verstraete2004mpdo,feiguin2005thermal,paeckel2019time} in imaginary time by time-evolving block decimation (TEBD)~\cite{vidal2004tebd}. In the weak-coupling limit, the protocol mimics a Lindbladian that satisfies detailed balance and converges to the Gibbs state~\cite{ding2026systembath}. Strong coupling ($\alpha=1$) converges rapidly in the number of rounds but saturates at larger local errors (Fig.~\ref{fig:gibbs-preparation}), whereas at $\alpha=0.25$ the two-site distance reaches $d_2\lesssim0.01$ at $\alpha^2n\approx6$. Lowering $\alpha$ during the protocol could therefore combine the fast initial convergence of strong coupling with the small final error of weak coupling.
\section{Conclusion and discussion}
\label{sec:conclusion}

We have introduced gauged optimization of locally purified density operators (GOLDEN). It compresses spatial bonds and auxiliary dimensions by optimizing auxiliary gates together with the neighboring LPDO tensors. The normalized purification residual bounds the trace distance between the density matrices with no system-size-dependent prefactor, so the compression error directly bounds the physical error.

We compared GOLDEN with earlier LPDO compression schemes, density-MPO evolution for free fermions, and Heisenberg-picture MPO evolution for interacting chains. These comparisons show that optimizing the auxiliary gauge improves accuracy at small auxiliary dimensions, while the LPDO representation keeps the state positive. Because coherent evolution, noise, and bath resets all act as channels on the purification, the same method simulates system--bath cooling and Gibbs sampling in chains of $L=40$ sites. Such simulations could also inform experiments such as the phase-decision protocol of Ref.~\cite{li2026phasedecision}, by identifying bath couplings, filter resolutions, and observation times for which competing phases are distinguishable, and by testing their robustness to gate noise and imperfect resets. Measurement with feedforward also fits the channel formulation. For measurement operators $M_m$ and outcome-dependent unitaries $F_m$, the products $F_mM_m$ are Kraus operators of a completely positive, trace-preserving channel~\cite{watrous2018theory}, which can be applied to the purification without sampling outcomes.

A natural extension is a more expressive auxiliary circuit. A general auxiliary unitary would be maximally expressive, but its cost can grow exponentially with $L$. Structure in specific problems, such as symmetries, may instead suggest more efficient circuit layouts. Such problem-adapted circuits could extend accurate LPDO simulations to longer times and more strongly correlated open systems.

GOLDEN can also be generalized to higher spatial dimensions. Purifications built on projected entangled-pair states~\cite{verstraete2008advphys,cirac2021mps} have the same auxiliary gauge freedom, and Eq.~\eqref{eq:trace-purification-bound} holds in any geometry. Since contraction costs grow steeply with bond dimension in higher dimensions, reducing spatial entanglement by gauge optimization would be even more valuable there, and could enable positivity-preserving simulations of noisy circuits and system--bath algorithms on two- or higher-dimensional systems.
\begin{acknowledgments}
We thank Garnet Kin-Lic Chan for helpful discussions. This material is based upon work supported by the U.S. Department of Energy, Office of Science, Accelerated Research in Quantum Computing Centers, Quantum Utility through Advanced Computational Quantum Algorithms, under Grant No.~DE-SC0025572 (Y.Y., R.C., H.L., L.L.), and by the Challenge Institute for Quantum Computation (CIQC) funded by the National Science Foundation (NSF) through Grant No.~OMA-2016245 (L.L.). L.L. is a Simons Investigator in Mathematics. Y.Y. and H.L. thank the Department of Computing and Mathematical Sciences at Caltech, where part of this work was done, for its hospitality.

We used OpenAI's GPT-5.6 Sol and GPT-6 Astra and Anthropic's Claude Opus 5.5 to assist with theoretical derivations, code development, and manuscript preparation. We reviewed the AI-assisted material and take full responsibility for the content of this work.
\end{acknowledgments}

\section*{Data availability}
The code used to generate the data in this article is available from Ref.~\cite{lpdo_code}.
\appendix
\setcounter{secnumdepth}{2}
\section{The physical error bound}
\label{app:global-mpu}

To obtain Eq.~\eqref{eq:trace-purification-bound}, let us denote $C=\widehat WV^\dagger$, where $\widehat W$ is the normalized version of $W$, so that $CC^\dagger=\rho(W)$ and $\norm C_F=\norm A_F=1$. The identity
\begin{equation}
 \rho(A)-\rho(W)=(A-C)A^\dagger+C(A-C)^\dagger
\end{equation}
and the Schatten-norm inequality $\norm{XY^\dagger}_1\le\norm X_F\norm Y_F$ for compatible matrices $X,Y$~\cite{watrous2018theory} imply
\begin{equation}
 \norm{\rho(A)-\rho(W)}_1
 \le (\norm A_F+\norm C_F)\delta_{\rm pur}=2\delta_{\rm pur},
 \label{eq:mpu-trace-bound-proof}
\end{equation}
where $\delta_{\rm pur} = \norm{A-C}_F$ is the normalized purification residual.
Thus the residual bounds the trace distance of the full density matrices independently of system size~\cite{werner2016positive}. Partial tracing cannot increase this distance~\cite{watrous2018theory}, and hence for any bounded observable $\hat O$, it gives
\begin{equation}
 |\Tr[\hat O(\rho(A)-\rho(W))]|\le2\norm{\hat O}_\infty\delta_{\rm pur},
\end{equation}
where $\norm{\cdot}_\infty$ denotes the operator norm.
\section{Local purification disentangling}
\label{app:local-disentangling}

IPD~\cite{hauschild2018purifications,muller2024compression} reduces the spatial entanglement of a purification by local unitaries on its auxiliary legs before truncation. At bond $i$, it contracts the neighboring LPDO pair, taken as the orthogonality center, and applies a two-site unitary $G_i$ to its auxiliary legs. The gate is chosen to minimize the entanglement between the two sites, measured by the R\'enyi-2 entropy $S_2(\rho)=-\log_2\Tr\rho^2$ of the reduced density matrix of site $i$,
\begin{equation}
 \mathcal L(G_i)=S_2 \left(\vcenter{\hbox{\includegraphics{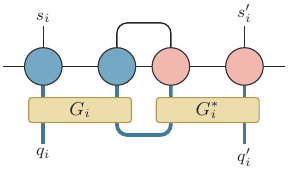}}}\right),
 \label{eq:ipd-loss}
\end{equation}
which contracts the normalized gated pair (blue) with its complex conjugate (red) over the legs of site $i+1$. We minimize $\mathcal L$ by conjugate gradients on the Hermitian generator of $G_i$. An SVD then splits the gated pair, absorbing $G_i$ into the two LPDO tensors and keeping at most $D$ singular values above a small relative threshold,
\begin{equation}
 \vcenter{\hbox{\includegraphics{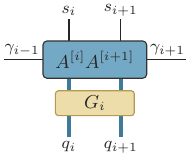}}}
 \;\xrightarrow{\ \mathrm{SVD}\ }\;
 \vcenter{\hbox{\includegraphics{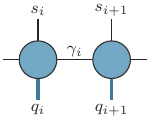}}}.
 \label{eq:ipd-bond}
\end{equation}
We then move on to the next bond and optimize a new gate with the updated LPDO. The bonds are visited in a staircase, and after the final sweep the Kraus indices are compressed by local isometries $E_i$, obtained from SVDs of the site tensors across their Kraus indices in canonical form, as in the simple initialization.

The IPD sweeps supply the circuit $U$ and the isometries $E$ for the disentangler initialization of Sec.~\ref{sec:polar-compression}. A single left-to-right sweep, for example, gives
\begin{equation}
 W\;\simeq\;\vcenter{\hbox{\includegraphics{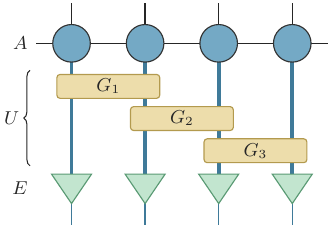}}}.
 \label{eq:ipd-sweep}
\end{equation}
The circuit on the right-hand side is equivalent to the IPD-optimized LPDO, up to virtual bond truncations in the SVDs in Eq.~\eqref{eq:ipd-bond}.
\section{Computational cost of gauged LPDO compression}
\label{app:computational-cost}

We estimate the cost of one sweep, which visits every gate once with a fixed number of trials and pair refits per visit. We take the target dimensions to scale as the compressed ones, $\widetilde D=\mathcal O(D)$ and $\widetilde K=\mathcal O(K)$, treat the physical dimension as a constant, and keep the number of MPU periods fixed. We decompose each two-site gate into two Schmidt factors, one per site, joined by its operator Schmidt bond of dimension at most $\widetilde K^2$,
\begin{equation}
 \vcenter{\hbox{\includegraphics{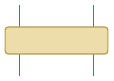}}}
 \;=\;
 \vcenter{\hbox{\includegraphics{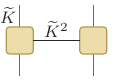}}}.
 \label{eq:mpu-period-mpo}
\end{equation}
A spatial cut crosses one such bond per period, so the circuit has bond dimension $\mathcal O(K^{2h})$.

With this circuit bond dimension, all local updates follow from the overlap of Eq.~\eqref{eq:global-isometry-cost}, with $A$, $W$, and the gates kept as separate tensors. The left environment $L_i$ has $\mathcal O(D^2K^{2h})$ entries and advances by one site as
\begin{equation}
 \vcenter{\hbox{\includegraphics{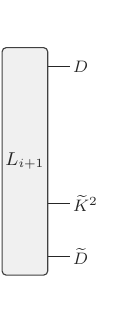}}}
 \;=\;
 \vcenter{\hbox{\includegraphics{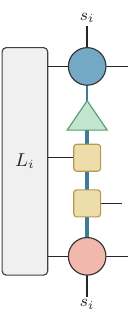}}},
 \label{eq:mpu-environment}
\end{equation}
where the trace joins the physical legs $s_i$, and thin and thick legs carry the compressed and target auxiliary spaces, as in Fig.~\ref{fig:algorithm}. Absorbing the embedding $E_i$ into the adjacent Schmidt factor can only lower its dimensions. Absorbing $W$ and $A^*$ costs $\mathcal O(D^3K^{2h+1})$, and applying the Schmidt factors $\mathcal O(D^2K^{2h+3})$. With cached left and right environments, a sweep needs $\mathcal O(L)$ such steps.

\label{app:local-updates} These environments determine both the LPDO and gate updates. At each gate visit, we first refit the neighboring LPDO pair with the gate fixed. Since the exterior tensors of $W$ are in canonical form, this is a two-site fit of $AV$ in the exterior bases of $W$~\cite{paeckel2019time}, whose projected target $C_j$ follows from the environments. The two open auxiliary legs raise its cost to $\mathcal O(D^3K^{2h+2})$. The same contractions give the $\widetilde K^2\times\widetilde K^2$ gate environment $\Gamma_j$, whose polar decomposition, at cost $\mathcal O(K^6)$, gives the proposal $G_j^\star$ of Eq.~\eqref{eq:mpu-gate-environment}. We also try overrelaxed updates~\cite{oseledets2023overrelaxation},
\begin{equation}
 G_j^{(\lambda)}=\mathcal P\bigl[(1-\lambda)G_j+\lambda G_j^\star\bigr],\quad
 \lambda\in\{1,1.5,2\},
 \label{eq:gate-overrelaxation}
\end{equation}
where $G_j$ is the current gate and $\mathcal P$ takes the unitary polar factor. The trial $\lambda=1$ is the polar proposal, and the larger values extrapolate beyond it before the polar projection. We refit the pair for each trial, retaining its norm during the fit. Since the exterior bases are orthonormal and the circuit is isometric, the optimal loss is the squared target norm minus the weight retained by the truncated SVD of $C_j$, so one SVD scores each trial. We compare these trials with the refit at the current gate and keep the best gate and pair.

Summing over the gate visits gives the sweep cost. When $D,L\gg K$, pair refits dominate the cost of a sweep and give
\begin{equation}
 T_{\rm sweep}
 =\mathcal O(LD^3K^{2h+2}).
 \label{eq:mpu-cycle-cost}
\end{equation}
The cached environments dominate the memory, with $\mathcal O(LD^2K^{2h})$ entries. These leading terms give the GOLDEN row of Table~\ref{tab:compression-complexity}.
\bibliography{references}

\begin{thebibliography}{88}%
\makeatletter
\providecommand \@ifxundefined [1]{%
 \@ifx{#1\undefined}
}%
\providecommand \@ifnum [1]{%
 \ifnum #1\expandafter \@firstoftwo
 \else \expandafter \@secondoftwo
 \fi
}%
\providecommand \@ifx [1]{%
 \ifx #1\expandafter \@firstoftwo
 \else \expandafter \@secondoftwo
 \fi
}%
\providecommand \natexlab [1]{#1}%
\providecommand \enquote  [1]{``#1''}%
\providecommand \bibnamefont  [1]{#1}%
\providecommand \bibfnamefont [1]{#1}%
\providecommand \citenamefont [1]{#1}%
\providecommand \href@noop [0]{\@secondoftwo}%
\providecommand \href [0]{\begingroup \@sanitize@url \@href}%
\providecommand \@href[1]{\@@startlink{#1}\@@href}%
\providecommand \@@href[1]{\endgroup#1\@@endlink}%
\providecommand \@sanitize@url [0]{\catcode `\\12\catcode `\$12\catcode
  `\&12\catcode `\#12\catcode `\^12\catcode `\_12\catcode `\%12\relax}%
\providecommand \@@startlink[1]{}%
\providecommand \@@endlink[0]{}%
\providecommand \url  [0]{\begingroup\@sanitize@url \@url }%
\providecommand \@url [1]{\endgroup\@href {#1}{\urlprefix }}%
\providecommand \urlprefix  [0]{URL }%
\providecommand \Eprint [0]{\href }%
\providecommand \doibase [0]{https://doi.org/}%
\providecommand \selectlanguage [0]{\@gobble}%
\providecommand \bibinfo  [0]{\@secondoftwo}%
\providecommand \bibfield  [0]{\@secondoftwo}%
\providecommand \translation [1]{[#1]}%
\providecommand \BibitemOpen [0]{}%
\providecommand \bibitemStop [0]{}%
\providecommand \bibitemNoStop [0]{.\EOS\space}%
\providecommand \EOS [0]{\spacefactor3000\relax}%
\providecommand \BibitemShut  [1]{\csname bibitem#1\endcsname}%
\let\auto@bib@innerbib\@empty
\bibitem [{\citenamefont {Harrington}\ \emph {et~al.}(2022)\citenamefont
  {Harrington}, \citenamefont {Mueller},\ and\ \citenamefont
  {Murch}}]{harrington2022engineered}%
  \BibitemOpen
  \bibfield  {author} {\bibinfo {author} {\bibfnamefont {P.~M.}\ \bibnamefont
  {Harrington}}, \bibinfo {author} {\bibfnamefont {E.~J.}\ \bibnamefont
  {Mueller}},\ and\ \bibinfo {author} {\bibfnamefont {K.~W.}\ \bibnamefont
  {Murch}},\ }\bibfield  {title} {\bibinfo {title} {Engineered dissipation for
  quantum information science},\ }\href
  {https://doi.org/10.1038/s42254-022-00494-8} {\bibfield  {journal} {\bibinfo
  {journal} {Nat. Rev. Phys.}\ }\textbf {\bibinfo {volume} {4}},\ \bibinfo
  {pages} {660} (\bibinfo {year} {2022})}\BibitemShut {NoStop}%
\bibitem [{\citenamefont {Verstraete}\ \emph {et~al.}(2009)\citenamefont
  {Verstraete}, \citenamefont {Wolf},\ and\ \citenamefont
  {Cirac}}]{verstraete2009dissipation}%
  \BibitemOpen
  \bibfield  {author} {\bibinfo {author} {\bibfnamefont {F.}~\bibnamefont
  {Verstraete}}, \bibinfo {author} {\bibfnamefont {M.~M.}\ \bibnamefont
  {Wolf}},\ and\ \bibinfo {author} {\bibfnamefont {J.~I.}\ \bibnamefont
  {Cirac}},\ }\bibfield  {title} {\bibinfo {title} {Quantum computation and
  quantum-state engineering driven by dissipation},\ }\href
  {https://doi.org/10.1038/nphys1342} {\bibfield  {journal} {\bibinfo
  {journal} {Nat. Phys.}\ }\textbf {\bibinfo {volume} {5}},\ \bibinfo {pages}
  {633} (\bibinfo {year} {2009})}\BibitemShut {NoStop}%
\bibitem [{\citenamefont {Kraus}\ \emph {et~al.}(2008)\citenamefont {Kraus},
  \citenamefont {B{\"u}chler}, \citenamefont {Diehl}, \citenamefont {Kantian},
  \citenamefont {Micheli},\ and\ \citenamefont
  {Zoller}}]{kraus2008preparation}%
  \BibitemOpen
  \bibfield  {author} {\bibinfo {author} {\bibfnamefont {B.}~\bibnamefont
  {Kraus}}, \bibinfo {author} {\bibfnamefont {H.~P.}\ \bibnamefont
  {B{\"u}chler}}, \bibinfo {author} {\bibfnamefont {S.}~\bibnamefont {Diehl}},
  \bibinfo {author} {\bibfnamefont {A.}~\bibnamefont {Kantian}}, \bibinfo
  {author} {\bibfnamefont {A.}~\bibnamefont {Micheli}},\ and\ \bibinfo {author}
  {\bibfnamefont {P.}~\bibnamefont {Zoller}},\ }\bibfield  {title} {\bibinfo
  {title} {Preparation of entangled states by quantum {Markov} processes},\
  }\href {https://doi.org/10.1103/PhysRevA.78.042307} {\bibfield  {journal}
  {\bibinfo  {journal} {Phys. Rev. A}\ }\textbf {\bibinfo {volume} {78}},\
  \bibinfo {pages} {042307} (\bibinfo {year} {2008})}\BibitemShut {NoStop}%
\bibitem [{\citenamefont {Diehl}\ \emph {et~al.}(2008)\citenamefont {Diehl},
  \citenamefont {Micheli}, \citenamefont {Kantian}, \citenamefont {Kraus},
  \citenamefont {B{\"u}chler},\ and\ \citenamefont
  {Zoller}}]{diehl2008reservoir}%
  \BibitemOpen
  \bibfield  {author} {\bibinfo {author} {\bibfnamefont {S.}~\bibnamefont
  {Diehl}}, \bibinfo {author} {\bibfnamefont {A.}~\bibnamefont {Micheli}},
  \bibinfo {author} {\bibfnamefont {A.}~\bibnamefont {Kantian}}, \bibinfo
  {author} {\bibfnamefont {B.}~\bibnamefont {Kraus}}, \bibinfo {author}
  {\bibfnamefont {H.~P.}\ \bibnamefont {B{\"u}chler}},\ and\ \bibinfo {author}
  {\bibfnamefont {P.}~\bibnamefont {Zoller}},\ }\bibfield  {title} {\bibinfo
  {title} {Quantum states and phases in driven open quantum systems with cold
  atoms},\ }\href {https://doi.org/10.1038/nphys1073} {\bibfield  {journal}
  {\bibinfo  {journal} {Nat. Phys.}\ }\textbf {\bibinfo {volume} {4}},\
  \bibinfo {pages} {878} (\bibinfo {year} {2008})}\BibitemShut {NoStop}%
\bibitem [{\citenamefont {Polla}\ \emph {et~al.}(2021)\citenamefont {Polla},
  \citenamefont {Herasymenko},\ and\ \citenamefont
  {O'Brien}}]{polla2021cooling}%
  \BibitemOpen
  \bibfield  {author} {\bibinfo {author} {\bibfnamefont {S.}~\bibnamefont
  {Polla}}, \bibinfo {author} {\bibfnamefont {Y.}~\bibnamefont {Herasymenko}},\
  and\ \bibinfo {author} {\bibfnamefont {T.~E.}\ \bibnamefont {O'Brien}},\
  }\bibfield  {title} {\bibinfo {title} {Quantum digital cooling},\ }\href
  {https://doi.org/10.1103/PhysRevA.104.012414} {\bibfield  {journal} {\bibinfo
   {journal} {Phys. Rev. A}\ }\textbf {\bibinfo {volume} {104}},\ \bibinfo
  {pages} {012414} (\bibinfo {year} {2021})}\BibitemShut {NoStop}%
\bibitem [{\citenamefont {Alcalde~Puente}\ \emph {et~al.}(2024)\citenamefont
  {Alcalde~Puente}, \citenamefont {Motzoi}, \citenamefont {Calarco},
  \citenamefont {Morigi},\ and\ \citenamefont
  {Rizzi}}]{AlcaldePuente2024AncillaResetting}%
  \BibitemOpen
  \bibfield  {author} {\bibinfo {author} {\bibfnamefont {D.}~\bibnamefont
  {Alcalde~Puente}}, \bibinfo {author} {\bibfnamefont {F.}~\bibnamefont
  {Motzoi}}, \bibinfo {author} {\bibfnamefont {T.}~\bibnamefont {Calarco}},
  \bibinfo {author} {\bibfnamefont {G.}~\bibnamefont {Morigi}},\ and\ \bibinfo
  {author} {\bibfnamefont {M.}~\bibnamefont {Rizzi}},\ }\bibfield  {title}
  {\bibinfo {title} {Quantum state preparation via engineered ancilla
  resetting},\ }\href {https://doi.org/10.22331/q-2024-03-27-1299} {\bibfield
  {journal} {\bibinfo  {journal} {Quantum}\ }\textbf {\bibinfo {volume} {8}},\
  \bibinfo {pages} {1299} (\bibinfo {year} {2024})}\BibitemShut {NoStop}%
\bibitem [{\citenamefont {Ding}\ \emph
  {et~al.}(2024{\natexlab{a}})\citenamefont {Ding}, \citenamefont {Chen},\ and\
  \citenamefont {Lin}}]{ding2024singleancilla}%
  \BibitemOpen
  \bibfield  {author} {\bibinfo {author} {\bibfnamefont {Z.}~\bibnamefont
  {Ding}}, \bibinfo {author} {\bibfnamefont {C.-F.}\ \bibnamefont {Chen}},\
  and\ \bibinfo {author} {\bibfnamefont {L.}~\bibnamefont {Lin}},\ }\bibfield
  {title} {\bibinfo {title} {Single-ancilla ground state preparation via
  {Lindbladians}},\ }\href {https://doi.org/10.1103/PhysRevResearch.6.033147}
  {\bibfield  {journal} {\bibinfo  {journal} {Phys. Rev. Res.}\ }\textbf
  {\bibinfo {volume} {6}},\ \bibinfo {pages} {033147} (\bibinfo {year}
  {2024}{\natexlab{a}})}\BibitemShut {NoStop}%
\bibitem [{\citenamefont {Marti}\ \emph {et~al.}(2025)\citenamefont {Marti},
  \citenamefont {Mansuroglu},\ and\ \citenamefont
  {Hartmann}}]{marti2025cooling}%
  \BibitemOpen
  \bibfield  {author} {\bibinfo {author} {\bibfnamefont {L.}~\bibnamefont
  {Marti}}, \bibinfo {author} {\bibfnamefont {R.}~\bibnamefont {Mansuroglu}},\
  and\ \bibinfo {author} {\bibfnamefont {M.~J.}\ \bibnamefont {Hartmann}},\
  }\bibfield  {title} {\bibinfo {title} {Efficient quantum cooling algorithm
  for fermionic systems},\ }\href {https://doi.org/10.22331/q-2025-02-18-1635}
  {\bibfield  {journal} {\bibinfo  {journal} {Quantum}\ }\textbf {\bibinfo
  {volume} {9}},\ \bibinfo {pages} {1635} (\bibinfo {year} {2025})}\BibitemShut
  {NoStop}%
\bibitem [{\citenamefont {Lloyd}\ \emph {et~al.}(2025)\citenamefont {Lloyd},
  \citenamefont {Michailidis}, \citenamefont {Mi}, \citenamefont
  {Smelyanskiy},\ and\ \citenamefont {Abanin}}]{lloyd2025cooling}%
  \BibitemOpen
  \bibfield  {author} {\bibinfo {author} {\bibfnamefont {J.}~\bibnamefont
  {Lloyd}}, \bibinfo {author} {\bibfnamefont {A.~A.}\ \bibnamefont
  {Michailidis}}, \bibinfo {author} {\bibfnamefont {X.}~\bibnamefont {Mi}},
  \bibinfo {author} {\bibfnamefont {V.}~\bibnamefont {Smelyanskiy}},\ and\
  \bibinfo {author} {\bibfnamefont {D.~A.}\ \bibnamefont {Abanin}},\ }\bibfield
   {title} {\bibinfo {title} {Quasiparticle cooling algorithms for quantum
  many-body state preparation},\ }\href
  {https://doi.org/10.1103/PRXQuantum.6.010361} {\bibfield  {journal} {\bibinfo
   {journal} {PRX Quantum}\ }\textbf {\bibinfo {volume} {6}},\ \bibinfo {pages}
  {010361} (\bibinfo {year} {2025})}\BibitemShut {NoStop}%
\bibitem [{\citenamefont {Zhan}\ \emph {et~al.}(2026)\citenamefont {Zhan},
  \citenamefont {Ding}, \citenamefont {Huhn}, \citenamefont {Gray},
  \citenamefont {Preskill}, \citenamefont {Chan},\ and\ \citenamefont
  {Lin}}]{zhan2026rapid}%
  \BibitemOpen
  \bibfield  {author} {\bibinfo {author} {\bibfnamefont {Y.}~\bibnamefont
  {Zhan}}, \bibinfo {author} {\bibfnamefont {Z.}~\bibnamefont {Ding}}, \bibinfo
  {author} {\bibfnamefont {J.}~\bibnamefont {Huhn}}, \bibinfo {author}
  {\bibfnamefont {J.}~\bibnamefont {Gray}}, \bibinfo {author} {\bibfnamefont
  {J.}~\bibnamefont {Preskill}}, \bibinfo {author} {\bibfnamefont {G.~K.-L.}\
  \bibnamefont {Chan}},\ and\ \bibinfo {author} {\bibfnamefont
  {L.}~\bibnamefont {Lin}},\ }\bibfield  {title} {\bibinfo {title} {Rapid
  quantum ground state preparation via dissipative dynamics},\ }\href
  {https://doi.org/10.1103/wzb3-dbg9} {\bibfield  {journal} {\bibinfo
  {journal} {Phys. Rev. X}\ }\textbf {\bibinfo {volume} {16}},\ \bibinfo
  {pages} {011004} (\bibinfo {year} {2026})}\BibitemShut {NoStop}%
\bibitem [{\citenamefont {Molpeceres}\ \emph {et~al.}(2025)\citenamefont
  {Molpeceres}, \citenamefont {Lu}, \citenamefont {Cirac},\ and\ \citenamefont
  {Kraus}}]{molpeceres2025cooling}%
  \BibitemOpen
  \bibfield  {author} {\bibinfo {author} {\bibfnamefont {D.}~\bibnamefont
  {Molpeceres}}, \bibinfo {author} {\bibfnamefont {S.}~\bibnamefont {Lu}},
  \bibinfo {author} {\bibfnamefont {J.~I.}\ \bibnamefont {Cirac}},\ and\
  \bibinfo {author} {\bibfnamefont {B.}~\bibnamefont {Kraus}},\ }\bibfield
  {title} {\bibinfo {title} {Quantum algorithms for cooling: A simple case
  study},\ }\href {https://doi.org/10.1103/4hx7-xnhw} {\bibfield  {journal}
  {\bibinfo  {journal} {Phys. Rev. Res.}\ }\textbf {\bibinfo {volume} {7}},\
  \bibinfo {pages} {033162} (\bibinfo {year} {2025})}\BibitemShut {NoStop}%
\bibitem [{\citenamefont {Ding}\ \emph
  {et~al.}(2026{\natexlab{a}})\citenamefont {Ding}, \citenamefont {Zhan},
  \citenamefont {Preskill},\ and\ \citenamefont {Lin}}]{ding2026systembath}%
  \BibitemOpen
  \bibfield  {author} {\bibinfo {author} {\bibfnamefont {Z.}~\bibnamefont
  {Ding}}, \bibinfo {author} {\bibfnamefont {Y.}~\bibnamefont {Zhan}}, \bibinfo
  {author} {\bibfnamefont {J.}~\bibnamefont {Preskill}},\ and\ \bibinfo
  {author} {\bibfnamefont {L.}~\bibnamefont {Lin}},\ }\bibfield  {title}
  {\bibinfo {title} {Simple and efficient end-to-end quantum thermal and ground
  state preparation},\ }\href {https://doi.org/10.1038/s41567-026-03389-y}
  {\bibfield  {journal} {\bibinfo  {journal} {Nat. Phys.}\ }\textbf {\bibinfo
  {volume} {22}},\ \bibinfo {pages} {1679} (\bibinfo {year}
  {2026}{\natexlab{a}})}\BibitemShut {NoStop}%
\bibitem [{\citenamefont {Molpeceres}\ \emph {et~al.}(2026)\citenamefont
  {Molpeceres}, \citenamefont {Lu}, \citenamefont {Cirac},\ and\ \citenamefont
  {Kraus}}]{molpeceres2026cooling}%
  \BibitemOpen
  \bibfield  {author} {\bibinfo {author} {\bibfnamefont {D.}~\bibnamefont
  {Molpeceres}}, \bibinfo {author} {\bibfnamefont {S.}~\bibnamefont {Lu}},
  \bibinfo {author} {\bibfnamefont {J.~I.}\ \bibnamefont {Cirac}},\ and\
  \bibinfo {author} {\bibfnamefont {B.}~\bibnamefont {Kraus}},\ }\bibfield
  {title} {\bibinfo {title} {Benchmark of quantum algorithms for ground state
  preparation in the presence of noise},\ }\href
  {https://doi.org/10.22323/422920260824090047} {\bibfield  {journal} {\bibinfo
   {journal} {J. Quantum Sci.}\ }\textbf {\bibinfo {volume} {1}},\ \bibinfo
  {pages} {001004} (\bibinfo {year} {2026})}\BibitemShut {NoStop}%
\bibitem [{\citenamefont {Ding}\ \emph
  {et~al.}(2026{\natexlab{b}})\citenamefont {Ding}, \citenamefont {Lin},\ and\
  \citenamefont {Wang}}]{ding2026sublinear}%
  \BibitemOpen
  \bibfield  {author} {\bibinfo {author} {\bibfnamefont {Z.}~\bibnamefont
  {Ding}}, \bibinfo {author} {\bibfnamefont {L.}~\bibnamefont {Lin}},\ and\
  \bibinfo {author} {\bibfnamefont {K.}~\bibnamefont {Wang}},\ }\href@noop {}
  {\bibinfo {title} {Sublinear thermal state and ground state preparation for
  free fermions via system-bath interaction}} (\bibinfo {year}
  {2026}{\natexlab{b}}),\ \Eprint {https://arxiv.org/abs/2610.35370}
  {arXiv:2610.35370 [quant-ph]} \BibitemShut {NoStop}%
\bibitem [{\citenamefont {Terhal}\ and\ \citenamefont
  {DiVincenzo}(2000)}]{terhal2000equilibration}%
  \BibitemOpen
  \bibfield  {author} {\bibinfo {author} {\bibfnamefont {B.~M.}\ \bibnamefont
  {Terhal}}\ and\ \bibinfo {author} {\bibfnamefont {D.~P.}\ \bibnamefont
  {DiVincenzo}},\ }\bibfield  {title} {\bibinfo {title} {Problem of
  equilibration and the computation of correlation functions on a quantum
  computer},\ }\href {https://doi.org/10.1103/PhysRevA.61.022301} {\bibfield
  {journal} {\bibinfo  {journal} {Phys. Rev. A}\ }\textbf {\bibinfo {volume}
  {61}},\ \bibinfo {pages} {022301} (\bibinfo {year} {2000})}\BibitemShut
  {NoStop}%
\bibitem [{\citenamefont {Temme}\ \emph {et~al.}(2011)\citenamefont {Temme},
  \citenamefont {Osborne}, \citenamefont {Vollbrecht}, \citenamefont {Poulin},\
  and\ \citenamefont {Verstraete}}]{temme2011metropolis}%
  \BibitemOpen
  \bibfield  {author} {\bibinfo {author} {\bibfnamefont {K.}~\bibnamefont
  {Temme}}, \bibinfo {author} {\bibfnamefont {T.~J.}\ \bibnamefont {Osborne}},
  \bibinfo {author} {\bibfnamefont {K.~G.}\ \bibnamefont {Vollbrecht}},
  \bibinfo {author} {\bibfnamefont {D.}~\bibnamefont {Poulin}},\ and\ \bibinfo
  {author} {\bibfnamefont {F.}~\bibnamefont {Verstraete}},\ }\bibfield  {title}
  {\bibinfo {title} {Quantum {Metropolis} sampling},\ }\href
  {https://doi.org/10.1038/nature09770} {\bibfield  {journal} {\bibinfo
  {journal} {Nature}\ }\textbf {\bibinfo {volume} {471}},\ \bibinfo {pages}
  {87} (\bibinfo {year} {2011})}\BibitemShut {NoStop}%
\bibitem [{\citenamefont {Kastoryano}\ and\ \citenamefont
  {Brand{\~a}o}(2016)}]{kastoryano2016gibbs}%
  \BibitemOpen
  \bibfield  {author} {\bibinfo {author} {\bibfnamefont {M.~J.}\ \bibnamefont
  {Kastoryano}}\ and\ \bibinfo {author} {\bibfnamefont {F.~G. S.~L.}\
  \bibnamefont {Brand{\~a}o}},\ }\bibfield  {title} {\bibinfo {title} {Quantum
  {Gibbs} samplers: The commuting case},\ }\href
  {https://doi.org/10.1007/s00220-016-2641-8} {\bibfield  {journal} {\bibinfo
  {journal} {Commun. Math. Phys.}\ }\textbf {\bibinfo {volume} {344}},\
  \bibinfo {pages} {915} (\bibinfo {year} {2016})}\BibitemShut {NoStop}%
\bibitem [{\citenamefont {Metcalf}\ \emph {et~al.}(2022)\citenamefont
  {Metcalf}, \citenamefont {Stone}, \citenamefont {Klymko}, \citenamefont
  {Kemper}, \citenamefont {Sarovar},\ and\ \citenamefont
  {de~Jong}}]{metcalf2022qmcmc}%
  \BibitemOpen
  \bibfield  {author} {\bibinfo {author} {\bibfnamefont {M.}~\bibnamefont
  {Metcalf}}, \bibinfo {author} {\bibfnamefont {E.}~\bibnamefont {Stone}},
  \bibinfo {author} {\bibfnamefont {K.}~\bibnamefont {Klymko}}, \bibinfo
  {author} {\bibfnamefont {A.~F.}\ \bibnamefont {Kemper}}, \bibinfo {author}
  {\bibfnamefont {M.}~\bibnamefont {Sarovar}},\ and\ \bibinfo {author}
  {\bibfnamefont {W.~A.}\ \bibnamefont {de~Jong}},\ }\bibfield  {title}
  {\bibinfo {title} {Quantum {Markov} chain {Monte Carlo} with digital
  dissipative dynamics on quantum computers},\ }\href
  {https://doi.org/10.1088/2058-9565/ac546a} {\bibfield  {journal} {\bibinfo
  {journal} {Quantum Sci. Technol.}\ }\textbf {\bibinfo {volume} {7}},\
  \bibinfo {pages} {025017} (\bibinfo {year} {2022})}\BibitemShut {NoStop}%
\bibitem [{\citenamefont {Chen}\ \emph {et~al.}(2025)\citenamefont {Chen},
  \citenamefont {Kastoryano}, \citenamefont {Brand{\~a}o},\ and\ \citenamefont
  {Gily{\'e}n}}]{chen2025thermal}%
  \BibitemOpen
  \bibfield  {author} {\bibinfo {author} {\bibfnamefont {C.-F.}\ \bibnamefont
  {Chen}}, \bibinfo {author} {\bibfnamefont {M.}~\bibnamefont {Kastoryano}},
  \bibinfo {author} {\bibfnamefont {F.~G. S.~L.}\ \bibnamefont {Brand{\~a}o}},\
  and\ \bibinfo {author} {\bibfnamefont {A.}~\bibnamefont {Gily{\'e}n}},\
  }\bibfield  {title} {\bibinfo {title} {Efficient quantum thermal
  simulation},\ }\href {https://doi.org/10.1038/s41586-025-09583-x} {\bibfield
  {journal} {\bibinfo  {journal} {Nature}\ }\textbf {\bibinfo {volume} {646}},\
  \bibinfo {pages} {561} (\bibinfo {year} {2025})}\BibitemShut {NoStop}%
\bibitem [{\citenamefont {Chen}\ \emph {et~al.}(2023)\citenamefont {Chen},
  \citenamefont {Kastoryano},\ and\ \citenamefont
  {Gily{\'e}n}}]{chen2023gibbs}%
  \BibitemOpen
  \bibfield  {author} {\bibinfo {author} {\bibfnamefont {C.-F.}\ \bibnamefont
  {Chen}}, \bibinfo {author} {\bibfnamefont {M.~J.}\ \bibnamefont
  {Kastoryano}},\ and\ \bibinfo {author} {\bibfnamefont {A.}~\bibnamefont
  {Gily{\'e}n}},\ }\href@noop {} {\bibinfo {title} {An efficient and exact
  noncommutative quantum {Gibbs} sampler}} (\bibinfo {year} {2023}),\ \Eprint
  {https://arxiv.org/abs/2311.09207} {arXiv:2311.09207 [quant-ph]} \BibitemShut
  {NoStop}%
\bibitem [{\citenamefont {Ding}\ \emph {et~al.}(2025)\citenamefont {Ding},
  \citenamefont {Li},\ and\ \citenamefont {Lin}}]{ding2025gibbs}%
  \BibitemOpen
  \bibfield  {author} {\bibinfo {author} {\bibfnamefont {Z.}~\bibnamefont
  {Ding}}, \bibinfo {author} {\bibfnamefont {B.}~\bibnamefont {Li}},\ and\
  \bibinfo {author} {\bibfnamefont {L.}~\bibnamefont {Lin}},\ }\bibfield
  {title} {\bibinfo {title} {Efficient quantum {Gibbs} samplers with
  {Kubo--Martin--Schwinger} detailed balance condition},\ }\href
  {https://doi.org/10.1007/s00220-025-05235-3} {\bibfield  {journal} {\bibinfo
  {journal} {Commun. Math. Phys.}\ }\textbf {\bibinfo {volume} {406}},\
  \bibinfo {pages} {67} (\bibinfo {year} {2025})}\BibitemShut {NoStop}%
\bibitem [{\citenamefont {Rouz{\'e}}\ \emph {et~al.}(2026)\citenamefont
  {Rouz{\'e}}, \citenamefont {{Stilck Fran{\c{c}}a}},\ and\ \citenamefont
  {Alhambra}}]{rouze2026gibbs}%
  \BibitemOpen
  \bibfield  {author} {\bibinfo {author} {\bibfnamefont {C.}~\bibnamefont
  {Rouz{\'e}}}, \bibinfo {author} {\bibfnamefont {D.}~\bibnamefont {{Stilck
  Fran{\c{c}}a}}},\ and\ \bibinfo {author} {\bibfnamefont {{\'A}.~M.}\
  \bibnamefont {Alhambra}},\ }\bibfield  {title} {\bibinfo {title} {Optimal
  quantum algorithm for {Gibbs} state preparation},\ }\href
  {https://doi.org/10.1103/lhht-svmn} {\bibfield  {journal} {\bibinfo
  {journal} {Phys. Rev. Lett.}\ }\textbf {\bibinfo {volume} {136}},\ \bibinfo
  {pages} {060601} (\bibinfo {year} {2026})}\BibitemShut {NoStop}%
\bibitem [{\citenamefont {Hahn}\ \emph {et~al.}(2026)\citenamefont {Hahn},
  \citenamefont {Parameswaran},\ and\ \citenamefont
  {Placke}}]{hahn2026localdriving}%
  \BibitemOpen
  \bibfield  {author} {\bibinfo {author} {\bibfnamefont {D.}~\bibnamefont
  {Hahn}}, \bibinfo {author} {\bibfnamefont {S.~A.}\ \bibnamefont
  {Parameswaran}},\ and\ \bibinfo {author} {\bibfnamefont {B.}~\bibnamefont
  {Placke}},\ }\bibfield  {title} {\bibinfo {title} {Efficient quantum thermal
  state preparation via local driving: {Lindbladian} simulation with provable
  guarantees},\ }\href {https://doi.org/10.1103/b6mc-w34s} {\bibfield
  {journal} {\bibinfo  {journal} {Phys. Rev. B}\ }\textbf {\bibinfo {volume}
  {114}},\ \bibinfo {pages} {014302} (\bibinfo {year} {2026})}\BibitemShut
  {NoStop}%
\bibitem [{\citenamefont {Krauter}\ \emph {et~al.}(2011)\citenamefont
  {Krauter}, \citenamefont {Muschik}, \citenamefont {Jensen}, \citenamefont
  {Wasilewski}, \citenamefont {Petersen}, \citenamefont {Cirac},\ and\
  \citenamefont {Polzik}}]{krauter2011entanglement}%
  \BibitemOpen
  \bibfield  {author} {\bibinfo {author} {\bibfnamefont {H.}~\bibnamefont
  {Krauter}}, \bibinfo {author} {\bibfnamefont {C.~A.}\ \bibnamefont
  {Muschik}}, \bibinfo {author} {\bibfnamefont {K.}~\bibnamefont {Jensen}},
  \bibinfo {author} {\bibfnamefont {W.}~\bibnamefont {Wasilewski}}, \bibinfo
  {author} {\bibfnamefont {J.~M.}\ \bibnamefont {Petersen}}, \bibinfo {author}
  {\bibfnamefont {J.~I.}\ \bibnamefont {Cirac}},\ and\ \bibinfo {author}
  {\bibfnamefont {E.~S.}\ \bibnamefont {Polzik}},\ }\bibfield  {title}
  {\bibinfo {title} {Entanglement generated by dissipation and steady state
  entanglement of two macroscopic objects},\ }\href
  {https://doi.org/10.1103/PhysRevLett.107.080503} {\bibfield  {journal}
  {\bibinfo  {journal} {Phys. Rev. Lett.}\ }\textbf {\bibinfo {volume} {107}},\
  \bibinfo {pages} {080503} (\bibinfo {year} {2011})}\BibitemShut {NoStop}%
\bibitem [{\citenamefont {Barreiro}\ \emph {et~al.}(2011)\citenamefont
  {Barreiro}, \citenamefont {M{\"u}ller}, \citenamefont {Schindler},
  \citenamefont {Nigg}, \citenamefont {Monz}, \citenamefont {Chwalla},
  \citenamefont {Hennrich}, \citenamefont {Roos}, \citenamefont {Zoller},\ and\
  \citenamefont {Blatt}}]{barreiro2011open}%
  \BibitemOpen
  \bibfield  {author} {\bibinfo {author} {\bibfnamefont {J.~T.}\ \bibnamefont
  {Barreiro}}, \bibinfo {author} {\bibfnamefont {M.}~\bibnamefont
  {M{\"u}ller}}, \bibinfo {author} {\bibfnamefont {P.}~\bibnamefont
  {Schindler}}, \bibinfo {author} {\bibfnamefont {D.}~\bibnamefont {Nigg}},
  \bibinfo {author} {\bibfnamefont {T.}~\bibnamefont {Monz}}, \bibinfo {author}
  {\bibfnamefont {M.}~\bibnamefont {Chwalla}}, \bibinfo {author} {\bibfnamefont
  {M.}~\bibnamefont {Hennrich}}, \bibinfo {author} {\bibfnamefont {C.~F.}\
  \bibnamefont {Roos}}, \bibinfo {author} {\bibfnamefont {P.}~\bibnamefont
  {Zoller}},\ and\ \bibinfo {author} {\bibfnamefont {R.}~\bibnamefont
  {Blatt}},\ }\bibfield  {title} {\bibinfo {title} {An open-system quantum
  simulator with trapped ions},\ }\href {https://doi.org/10.1038/nature09801}
  {\bibfield  {journal} {\bibinfo  {journal} {Nature}\ }\textbf {\bibinfo
  {volume} {470}},\ \bibinfo {pages} {486} (\bibinfo {year}
  {2011})}\BibitemShut {NoStop}%
\bibitem [{\citenamefont {Shankar}\ \emph {et~al.}(2013)\citenamefont
  {Shankar}, \citenamefont {Hatridge}, \citenamefont {Leghtas}, \citenamefont
  {Sliwa}, \citenamefont {Narla}, \citenamefont {Vool}, \citenamefont {Girvin},
  \citenamefont {Frunzio}, \citenamefont {Mirrahimi},\ and\ \citenamefont
  {Devoret}}]{shankar2013autonomous}%
  \BibitemOpen
  \bibfield  {author} {\bibinfo {author} {\bibfnamefont {S.}~\bibnamefont
  {Shankar}}, \bibinfo {author} {\bibfnamefont {M.}~\bibnamefont {Hatridge}},
  \bibinfo {author} {\bibfnamefont {Z.}~\bibnamefont {Leghtas}}, \bibinfo
  {author} {\bibfnamefont {K.~M.}\ \bibnamefont {Sliwa}}, \bibinfo {author}
  {\bibfnamefont {A.}~\bibnamefont {Narla}}, \bibinfo {author} {\bibfnamefont
  {U.}~\bibnamefont {Vool}}, \bibinfo {author} {\bibfnamefont {S.~M.}\
  \bibnamefont {Girvin}}, \bibinfo {author} {\bibfnamefont {L.}~\bibnamefont
  {Frunzio}}, \bibinfo {author} {\bibfnamefont {M.}~\bibnamefont {Mirrahimi}},\
  and\ \bibinfo {author} {\bibfnamefont {M.~H.}\ \bibnamefont {Devoret}},\
  }\bibfield  {title} {\bibinfo {title} {Autonomously stabilized entanglement
  between two superconducting quantum bits},\ }\href
  {https://doi.org/10.1038/nature12802} {\bibfield  {journal} {\bibinfo
  {journal} {Nature}\ }\textbf {\bibinfo {volume} {504}},\ \bibinfo {pages}
  {419} (\bibinfo {year} {2013})}\BibitemShut {NoStop}%
\bibitem [{\citenamefont {Lin}\ \emph {et~al.}(2013)\citenamefont {Lin},
  \citenamefont {Gaebler}, \citenamefont {Reiter}, \citenamefont {Tan},
  \citenamefont {Bowler}, \citenamefont {S{\o}rensen}, \citenamefont
  {Leibfried},\ and\ \citenamefont {Wineland}}]{lin2013dissipative}%
  \BibitemOpen
  \bibfield  {author} {\bibinfo {author} {\bibfnamefont {Y.}~\bibnamefont
  {Lin}}, \bibinfo {author} {\bibfnamefont {J.~P.}\ \bibnamefont {Gaebler}},
  \bibinfo {author} {\bibfnamefont {F.}~\bibnamefont {Reiter}}, \bibinfo
  {author} {\bibfnamefont {T.~R.}\ \bibnamefont {Tan}}, \bibinfo {author}
  {\bibfnamefont {R.}~\bibnamefont {Bowler}}, \bibinfo {author} {\bibfnamefont
  {A.~S.}\ \bibnamefont {S{\o}rensen}}, \bibinfo {author} {\bibfnamefont
  {D.}~\bibnamefont {Leibfried}},\ and\ \bibinfo {author} {\bibfnamefont
  {D.~J.}\ \bibnamefont {Wineland}},\ }\bibfield  {title} {\bibinfo {title}
  {Dissipative production of a maximally entangled steady state of two quantum
  bits},\ }\href {https://doi.org/10.1038/nature12801} {\bibfield  {journal}
  {\bibinfo  {journal} {Nature}\ }\textbf {\bibinfo {volume} {504}},\ \bibinfo
  {pages} {415} (\bibinfo {year} {2013})}\BibitemShut {NoStop}%
\bibitem [{\citenamefont {Ma}\ \emph {et~al.}(2019)\citenamefont {Ma},
  \citenamefont {Saxberg}, \citenamefont {Owens}, \citenamefont {Leung},
  \citenamefont {Lu}, \citenamefont {Simon},\ and\ \citenamefont
  {Schuster}}]{ma2019mott}%
  \BibitemOpen
  \bibfield  {author} {\bibinfo {author} {\bibfnamefont {R.}~\bibnamefont
  {Ma}}, \bibinfo {author} {\bibfnamefont {B.}~\bibnamefont {Saxberg}},
  \bibinfo {author} {\bibfnamefont {C.}~\bibnamefont {Owens}}, \bibinfo
  {author} {\bibfnamefont {N.}~\bibnamefont {Leung}}, \bibinfo {author}
  {\bibfnamefont {Y.}~\bibnamefont {Lu}}, \bibinfo {author} {\bibfnamefont
  {J.}~\bibnamefont {Simon}},\ and\ \bibinfo {author} {\bibfnamefont {D.~I.}\
  \bibnamefont {Schuster}},\ }\bibfield  {title} {\bibinfo {title} {A
  dissipatively stabilized {Mott} insulator of photons},\ }\href
  {https://doi.org/10.1038/s41586-019-0897-9} {\bibfield  {journal} {\bibinfo
  {journal} {Nature}\ }\textbf {\bibinfo {volume} {566}},\ \bibinfo {pages}
  {51} (\bibinfo {year} {2019})}\BibitemShut {NoStop}%
\bibitem [{\citenamefont {Cole}\ \emph {et~al.}(2022)\citenamefont {Cole},
  \citenamefont {Erickson}, \citenamefont {Zarantonello}, \citenamefont {Horn},
  \citenamefont {Hou}, \citenamefont {Wu}, \citenamefont {Slichter},
  \citenamefont {Reiter}, \citenamefont {Koch},\ and\ \citenamefont
  {Leibfried}}]{cole2022dissipative}%
  \BibitemOpen
  \bibfield  {author} {\bibinfo {author} {\bibfnamefont {D.~C.}\ \bibnamefont
  {Cole}}, \bibinfo {author} {\bibfnamefont {S.~D.}\ \bibnamefont {Erickson}},
  \bibinfo {author} {\bibfnamefont {G.}~\bibnamefont {Zarantonello}}, \bibinfo
  {author} {\bibfnamefont {K.~P.}\ \bibnamefont {Horn}}, \bibinfo {author}
  {\bibfnamefont {P.-Y.}\ \bibnamefont {Hou}}, \bibinfo {author} {\bibfnamefont
  {J.~J.}\ \bibnamefont {Wu}}, \bibinfo {author} {\bibfnamefont {D.~H.}\
  \bibnamefont {Slichter}}, \bibinfo {author} {\bibfnamefont {F.}~\bibnamefont
  {Reiter}}, \bibinfo {author} {\bibfnamefont {C.~P.}\ \bibnamefont {Koch}},\
  and\ \bibinfo {author} {\bibfnamefont {D.}~\bibnamefont {Leibfried}},\
  }\bibfield  {title} {\bibinfo {title} {Resource-efficient dissipative
  entanglement of two trapped-ion qubits},\ }\href
  {https://doi.org/10.1103/PhysRevLett.128.080502} {\bibfield  {journal}
  {\bibinfo  {journal} {Phys. Rev. Lett.}\ }\textbf {\bibinfo {volume} {128}},\
  \bibinfo {pages} {080502} (\bibinfo {year} {2022})}\BibitemShut {NoStop}%
\bibitem [{\citenamefont {Mi}\ \emph {et~al.}(2024)\citenamefont {Mi} \emph
  {et~al.}}]{mi2024dissipation}%
  \BibitemOpen
  \bibfield  {author} {\bibinfo {author} {\bibfnamefont {X.}~\bibnamefont {Mi}}
  \emph {et~al.},\ }\bibfield  {title} {\bibinfo {title} {Stable
  quantum-correlated many-body states through engineered dissipation},\ }\href
  {https://doi.org/10.1126/science.adh9932} {\bibfield  {journal} {\bibinfo
  {journal} {Science}\ }\textbf {\bibinfo {volume} {383}},\ \bibinfo {pages}
  {1332} (\bibinfo {year} {2024})}\BibitemShut {NoStop}%
\bibitem [{\citenamefont {Karevski}\ and\ \citenamefont
  {Platini}(2009)}]{KarevskiPlatini2009RepeatedInteractions}%
  \BibitemOpen
  \bibfield  {author} {\bibinfo {author} {\bibfnamefont {D.}~\bibnamefont
  {Karevski}}\ and\ \bibinfo {author} {\bibfnamefont {T.}~\bibnamefont
  {Platini}},\ }\bibfield  {title} {\bibinfo {title} {Quantum nonequilibrium
  steady states induced by repeated interactions},\ }\href
  {https://doi.org/10.1103/PhysRevLett.102.207207} {\bibfield  {journal}
  {\bibinfo  {journal} {Phys. Rev. Lett.}\ }\textbf {\bibinfo {volume} {102}},\
  \bibinfo {pages} {207207} (\bibinfo {year} {2009})}\BibitemShut {NoStop}%
\bibitem [{\citenamefont {Purkayastha}\ \emph {et~al.}(2021)\citenamefont
  {Purkayastha}, \citenamefont {Guarnieri}, \citenamefont {Campbell},
  \citenamefont {Prior},\ and\ \citenamefont
  {Goold}}]{Purkayastha2021PeriodicallyRefreshedBaths}%
  \BibitemOpen
  \bibfield  {author} {\bibinfo {author} {\bibfnamefont {A.}~\bibnamefont
  {Purkayastha}}, \bibinfo {author} {\bibfnamefont {G.}~\bibnamefont
  {Guarnieri}}, \bibinfo {author} {\bibfnamefont {S.}~\bibnamefont {Campbell}},
  \bibinfo {author} {\bibfnamefont {J.}~\bibnamefont {Prior}},\ and\ \bibinfo
  {author} {\bibfnamefont {J.}~\bibnamefont {Goold}},\ }\bibfield  {title}
  {\bibinfo {title} {Periodically refreshed baths to simulate open quantum
  many-body dynamics},\ }\href {https://doi.org/10.1103/PhysRevB.104.045417}
  {\bibfield  {journal} {\bibinfo  {journal} {Phys. Rev. B}\ }\textbf {\bibinfo
  {volume} {104}},\ \bibinfo {pages} {045417} (\bibinfo {year}
  {2021})}\BibitemShut {NoStop}%
\bibitem [{\citenamefont {Ciccarello}\ \emph {et~al.}(2022)\citenamefont
  {Ciccarello}, \citenamefont {Lorenzo}, \citenamefont {Giovannetti},\ and\
  \citenamefont {Palma}}]{ciccarello2022collisions}%
  \BibitemOpen
  \bibfield  {author} {\bibinfo {author} {\bibfnamefont {F.}~\bibnamefont
  {Ciccarello}}, \bibinfo {author} {\bibfnamefont {S.}~\bibnamefont {Lorenzo}},
  \bibinfo {author} {\bibfnamefont {V.}~\bibnamefont {Giovannetti}},\ and\
  \bibinfo {author} {\bibfnamefont {G.~M.}\ \bibnamefont {Palma}},\ }\bibfield
  {title} {\bibinfo {title} {Quantum collision models: Open system dynamics
  from repeated interactions},\ }\href
  {https://doi.org/10.1016/j.physrep.2022.01.001} {\bibfield  {journal}
  {\bibinfo  {journal} {Phys. Rep.}\ }\textbf {\bibinfo {volume} {954}},\
  \bibinfo {pages} {1} (\bibinfo {year} {2022})}\BibitemShut {NoStop}%
\bibitem [{\citenamefont {Ding}\ \emph
  {et~al.}(2024{\natexlab{b}})\citenamefont {Ding}, \citenamefont {Li},\ and\
  \citenamefont {Lin}}]{ding2024hamiltonian}%
  \BibitemOpen
  \bibfield  {author} {\bibinfo {author} {\bibfnamefont {Z.}~\bibnamefont
  {Ding}}, \bibinfo {author} {\bibfnamefont {X.}~\bibnamefont {Li}},\ and\
  \bibinfo {author} {\bibfnamefont {L.}~\bibnamefont {Lin}},\ }\bibfield
  {title} {\bibinfo {title} {Simulating open quantum systems using
  {Hamiltonian} simulations},\ }\href
  {https://doi.org/10.1103/PRXQuantum.5.020332} {\bibfield  {journal} {\bibinfo
   {journal} {PRX Quantum}\ }\textbf {\bibinfo {volume} {5}},\ \bibinfo {pages}
  {020332} (\bibinfo {year} {2024}{\natexlab{b}})}\BibitemShut {NoStop}%
\bibitem [{\citenamefont {Daley}(2014)}]{daley2014trajectories}%
  \BibitemOpen
  \bibfield  {author} {\bibinfo {author} {\bibfnamefont {A.~J.}\ \bibnamefont
  {Daley}},\ }\bibfield  {title} {\bibinfo {title} {Quantum trajectories and
  open many-body quantum systems},\ }\href
  {https://doi.org/10.1080/00018732.2014.933502} {\bibfield  {journal}
  {\bibinfo  {journal} {Adv. Phys.}\ }\textbf {\bibinfo {volume} {63}},\
  \bibinfo {pages} {77} (\bibinfo {year} {2014})}\BibitemShut {NoStop}%
\bibitem [{\citenamefont {Jaschke}\ \emph {et~al.}(2019)\citenamefont
  {Jaschke}, \citenamefont {Montangero},\ and\ \citenamefont
  {Carr}}]{jaschke2019open}%
  \BibitemOpen
  \bibfield  {author} {\bibinfo {author} {\bibfnamefont {D.}~\bibnamefont
  {Jaschke}}, \bibinfo {author} {\bibfnamefont {S.}~\bibnamefont
  {Montangero}},\ and\ \bibinfo {author} {\bibfnamefont {L.~D.}\ \bibnamefont
  {Carr}},\ }\bibfield  {title} {\bibinfo {title} {One-dimensional many-body
  entangled open quantum systems with tensor network methods},\ }\href
  {https://doi.org/10.1088/2058-9565/aae724} {\bibfield  {journal} {\bibinfo
  {journal} {Quantum Sci. Technol.}\ }\textbf {\bibinfo {volume} {4}},\
  \bibinfo {pages} {013001} (\bibinfo {year} {2019})}\BibitemShut {NoStop}%
\bibitem [{\citenamefont {Weimer}\ \emph {et~al.}(2021)\citenamefont {Weimer},
  \citenamefont {Kshetrimayum},\ and\ \citenamefont
  {Or{\'u}s}}]{weimer2021open}%
  \BibitemOpen
  \bibfield  {author} {\bibinfo {author} {\bibfnamefont {H.}~\bibnamefont
  {Weimer}}, \bibinfo {author} {\bibfnamefont {A.}~\bibnamefont
  {Kshetrimayum}},\ and\ \bibinfo {author} {\bibfnamefont {R.}~\bibnamefont
  {Or{\'u}s}},\ }\bibfield  {title} {\bibinfo {title} {Simulation methods for
  open quantum many-body systems},\ }\href
  {https://doi.org/10.1103/RevModPhys.93.015008} {\bibfield  {journal}
  {\bibinfo  {journal} {Rev. Mod. Phys.}\ }\textbf {\bibinfo {volume} {93}},\
  \bibinfo {pages} {015008} (\bibinfo {year} {2021})}\BibitemShut {NoStop}%
\bibitem [{\citenamefont {P{\'e}rez-Garc{\'i}a}\ \emph
  {et~al.}(2007)\citenamefont {P{\'e}rez-Garc{\'i}a}, \citenamefont
  {Verstraete}, \citenamefont {Wolf},\ and\ \citenamefont
  {Cirac}}]{perezgarcia2007mps}%
  \BibitemOpen
  \bibfield  {author} {\bibinfo {author} {\bibfnamefont {D.}~\bibnamefont
  {P{\'e}rez-Garc{\'i}a}}, \bibinfo {author} {\bibfnamefont {F.}~\bibnamefont
  {Verstraete}}, \bibinfo {author} {\bibfnamefont {M.~M.}\ \bibnamefont
  {Wolf}},\ and\ \bibinfo {author} {\bibfnamefont {J.~I.}\ \bibnamefont
  {Cirac}},\ }\bibfield  {title} {\bibinfo {title} {Matrix product state
  representations},\ }\href {https://doi.org/10.26421/QIC7.5-6-1} {\bibfield
  {journal} {\bibinfo  {journal} {Quantum Inf. Comput.}\ }\textbf {\bibinfo
  {volume} {7}},\ \bibinfo {pages} {401} (\bibinfo {year} {2007})}\BibitemShut
  {NoStop}%
\bibitem [{\citenamefont {Verstraete}\ \emph {et~al.}(2008)\citenamefont
  {Verstraete}, \citenamefont {Murg},\ and\ \citenamefont
  {Cirac}}]{verstraete2008advphys}%
  \BibitemOpen
  \bibfield  {author} {\bibinfo {author} {\bibfnamefont {F.}~\bibnamefont
  {Verstraete}}, \bibinfo {author} {\bibfnamefont {V.}~\bibnamefont {Murg}},\
  and\ \bibinfo {author} {\bibfnamefont {J.~I.}\ \bibnamefont {Cirac}},\
  }\bibfield  {title} {\bibinfo {title} {Matrix product states, projected
  entangled pair states, and variational renormalization group methods for
  quantum spin systems},\ }\href {https://doi.org/10.1080/14789940801912366}
  {\bibfield  {journal} {\bibinfo  {journal} {Adv. Phys.}\ }\textbf {\bibinfo
  {volume} {57}},\ \bibinfo {pages} {143} (\bibinfo {year} {2008})}\BibitemShut
  {NoStop}%
\bibitem [{\citenamefont {Schollw{\"o}ck}(2011)}]{schollwock2011dmrg}%
  \BibitemOpen
  \bibfield  {author} {\bibinfo {author} {\bibfnamefont {U.}~\bibnamefont
  {Schollw{\"o}ck}},\ }\bibfield  {title} {\bibinfo {title} {The density-matrix
  renormalization group in the age of matrix product states},\ }\href
  {https://doi.org/10.1016/j.aop.2010.09.012} {\bibfield  {journal} {\bibinfo
  {journal} {Ann. Phys. (NY)}\ }\textbf {\bibinfo {volume} {326}},\ \bibinfo
  {pages} {96} (\bibinfo {year} {2011})}\BibitemShut {NoStop}%
\bibitem [{\citenamefont {Paeckel}\ \emph {et~al.}(2019)\citenamefont
  {Paeckel}, \citenamefont {K{\"o}hler}, \citenamefont {Swoboda}, \citenamefont
  {Manmana}, \citenamefont {Schollw{\"o}ck},\ and\ \citenamefont
  {Hubig}}]{paeckel2019time}%
  \BibitemOpen
  \bibfield  {author} {\bibinfo {author} {\bibfnamefont {S.}~\bibnamefont
  {Paeckel}}, \bibinfo {author} {\bibfnamefont {T.}~\bibnamefont {K{\"o}hler}},
  \bibinfo {author} {\bibfnamefont {A.}~\bibnamefont {Swoboda}}, \bibinfo
  {author} {\bibfnamefont {S.~R.}\ \bibnamefont {Manmana}}, \bibinfo {author}
  {\bibfnamefont {U.}~\bibnamefont {Schollw{\"o}ck}},\ and\ \bibinfo {author}
  {\bibfnamefont {C.}~\bibnamefont {Hubig}},\ }\bibfield  {title} {\bibinfo
  {title} {Time-evolution methods for matrix-product states},\ }\href
  {https://doi.org/10.1016/j.aop.2019.167998} {\bibfield  {journal} {\bibinfo
  {journal} {Ann. Phys. (NY)}\ }\textbf {\bibinfo {volume} {411}},\ \bibinfo
  {pages} {167998} (\bibinfo {year} {2019})}\BibitemShut {NoStop}%
\bibitem [{\citenamefont {Cirac}\ \emph {et~al.}(2021)\citenamefont {Cirac},
  \citenamefont {P{\'e}rez-Garc{\'\i}a}, \citenamefont {Schuch},\ and\
  \citenamefont {Verstraete}}]{cirac2021mps}%
  \BibitemOpen
  \bibfield  {author} {\bibinfo {author} {\bibfnamefont {J.~I.}\ \bibnamefont
  {Cirac}}, \bibinfo {author} {\bibfnamefont {D.}~\bibnamefont
  {P{\'e}rez-Garc{\'\i}a}}, \bibinfo {author} {\bibfnamefont {N.}~\bibnamefont
  {Schuch}},\ and\ \bibinfo {author} {\bibfnamefont {F.}~\bibnamefont
  {Verstraete}},\ }\bibfield  {title} {\bibinfo {title} {Matrix product states
  and projected entangled pair states: Concepts, symmetries, theorems},\ }\href
  {https://doi.org/10.1103/RevModPhys.93.045003} {\bibfield  {journal}
  {\bibinfo  {journal} {Rev. Mod. Phys.}\ }\textbf {\bibinfo {volume} {93}},\
  \bibinfo {pages} {045003} (\bibinfo {year} {2021})}\BibitemShut {NoStop}%
\bibitem [{\citenamefont {Hastings}(2006)}]{hastings2006locally}%
  \BibitemOpen
  \bibfield  {author} {\bibinfo {author} {\bibfnamefont {M.~B.}\ \bibnamefont
  {Hastings}},\ }\bibfield  {title} {\bibinfo {title} {Solving gapped
  {Hamiltonians} locally},\ }\href {https://doi.org/10.1103/PhysRevB.73.085115}
  {\bibfield  {journal} {\bibinfo  {journal} {Phys. Rev. B}\ }\textbf {\bibinfo
  {volume} {73}},\ \bibinfo {pages} {085115} (\bibinfo {year}
  {2006})}\BibitemShut {NoStop}%
\bibitem [{\citenamefont {Pirvu}\ \emph {et~al.}(2010)\citenamefont {Pirvu},
  \citenamefont {Murg}, \citenamefont {Cirac},\ and\ \citenamefont
  {Verstraete}}]{pirvu2010mpo}%
  \BibitemOpen
  \bibfield  {author} {\bibinfo {author} {\bibfnamefont {B.}~\bibnamefont
  {Pirvu}}, \bibinfo {author} {\bibfnamefont {V.}~\bibnamefont {Murg}},
  \bibinfo {author} {\bibfnamefont {J.~I.}\ \bibnamefont {Cirac}},\ and\
  \bibinfo {author} {\bibfnamefont {F.}~\bibnamefont {Verstraete}},\ }\bibfield
   {title} {\bibinfo {title} {Matrix product operator representations},\ }\href
  {https://doi.org/10.1088/1367-2630/12/2/025012} {\bibfield  {journal}
  {\bibinfo  {journal} {New J. Phys.}\ }\textbf {\bibinfo {volume} {12}},\
  \bibinfo {pages} {025012} (\bibinfo {year} {2010})}\BibitemShut {NoStop}%
\bibitem [{\citenamefont {{\v{Z}}nidari{\v{c}}}\ \emph
  {et~al.}(2008)\citenamefont {{\v{Z}}nidari{\v{c}}}, \citenamefont {Prosen},\
  and\ \citenamefont {Pi{\v{z}}orn}}]{znidaric2008thermal}%
  \BibitemOpen
  \bibfield  {author} {\bibinfo {author} {\bibfnamefont {M.}~\bibnamefont
  {{\v{Z}}nidari{\v{c}}}}, \bibinfo {author} {\bibfnamefont {T.}~\bibnamefont
  {Prosen}},\ and\ \bibinfo {author} {\bibfnamefont {I.}~\bibnamefont
  {Pi{\v{z}}orn}},\ }\bibfield  {title} {\bibinfo {title} {Complexity of
  thermal states in quantum spin chains},\ }\href
  {https://doi.org/10.1103/PhysRevA.78.022103} {\bibfield  {journal} {\bibinfo
  {journal} {Phys. Rev. A}\ }\textbf {\bibinfo {volume} {78}},\ \bibinfo
  {pages} {022103} (\bibinfo {year} {2008})}\BibitemShut {NoStop}%
\bibitem [{\citenamefont {Verstraete}\ \emph {et~al.}(2004)\citenamefont
  {Verstraete}, \citenamefont {Garc{\'i}a-Ripoll},\ and\ \citenamefont
  {Cirac}}]{verstraete2004mpdo}%
  \BibitemOpen
  \bibfield  {author} {\bibinfo {author} {\bibfnamefont {F.}~\bibnamefont
  {Verstraete}}, \bibinfo {author} {\bibfnamefont {J.~J.}\ \bibnamefont
  {Garc{\'i}a-Ripoll}},\ and\ \bibinfo {author} {\bibfnamefont {J.~I.}\
  \bibnamefont {Cirac}},\ }\bibfield  {title} {\bibinfo {title} {Matrix product
  density operators: Simulation of finite-temperature and dissipative
  systems},\ }\href {https://doi.org/10.1103/PhysRevLett.93.207204} {\bibfield
  {journal} {\bibinfo  {journal} {Phys. Rev. Lett.}\ }\textbf {\bibinfo
  {volume} {93}},\ \bibinfo {pages} {207204} (\bibinfo {year}
  {2004})}\BibitemShut {NoStop}%
\bibitem [{\citenamefont {Zwolak}\ and\ \citenamefont
  {Vidal}(2004)}]{zwolak2004mixed}%
  \BibitemOpen
  \bibfield  {author} {\bibinfo {author} {\bibfnamefont {M.}~\bibnamefont
  {Zwolak}}\ and\ \bibinfo {author} {\bibfnamefont {G.}~\bibnamefont {Vidal}},\
  }\bibfield  {title} {\bibinfo {title} {Mixed-state dynamics in
  one-dimensional quantum lattice systems: A time-dependent superoperator
  renormalization algorithm},\ }\href
  {https://doi.org/10.1103/PhysRevLett.93.207205} {\bibfield  {journal}
  {\bibinfo  {journal} {Phys. Rev. Lett.}\ }\textbf {\bibinfo {volume} {93}},\
  \bibinfo {pages} {207205} (\bibinfo {year} {2004})}\BibitemShut {NoStop}%
\bibitem [{\citenamefont {Cui}\ \emph {et~al.}(2015)\citenamefont {Cui},
  \citenamefont {Cirac},\ and\ \citenamefont
  {Ba{\~n}uls}}]{cui2015variational}%
  \BibitemOpen
  \bibfield  {author} {\bibinfo {author} {\bibfnamefont {J.}~\bibnamefont
  {Cui}}, \bibinfo {author} {\bibfnamefont {J.~I.}\ \bibnamefont {Cirac}},\
  and\ \bibinfo {author} {\bibfnamefont {M.~C.}\ \bibnamefont {Ba{\~n}uls}},\
  }\bibfield  {title} {\bibinfo {title} {Variational matrix product operators
  for the steady state of dissipative quantum systems},\ }\href
  {https://doi.org/10.1103/PhysRevLett.114.220601} {\bibfield  {journal}
  {\bibinfo  {journal} {Phys. Rev. Lett.}\ }\textbf {\bibinfo {volume} {114}},\
  \bibinfo {pages} {220601} (\bibinfo {year} {2015})}\BibitemShut {NoStop}%
\bibitem [{\citenamefont {Kliesch}\ \emph {et~al.}(2014)\citenamefont
  {Kliesch}, \citenamefont {Gross},\ and\ \citenamefont
  {Eisert}}]{kliesch2014npHard}%
  \BibitemOpen
  \bibfield  {author} {\bibinfo {author} {\bibfnamefont {M.}~\bibnamefont
  {Kliesch}}, \bibinfo {author} {\bibfnamefont {D.}~\bibnamefont {Gross}},\
  and\ \bibinfo {author} {\bibfnamefont {J.}~\bibnamefont {Eisert}},\
  }\bibfield  {title} {\bibinfo {title} {Matrix-product operators and states:
  {NP}-hardness and undecidability},\ }\href
  {https://doi.org/10.1103/PhysRevLett.113.160503} {\bibfield  {journal}
  {\bibinfo  {journal} {Phys. Rev. Lett.}\ }\textbf {\bibinfo {volume} {113}},\
  \bibinfo {pages} {160503} (\bibinfo {year} {2014})}\BibitemShut {NoStop}%
\bibitem [{\citenamefont {Feiguin}\ and\ \citenamefont
  {White}(2005)}]{feiguin2005thermal}%
  \BibitemOpen
  \bibfield  {author} {\bibinfo {author} {\bibfnamefont {A.~E.}\ \bibnamefont
  {Feiguin}}\ and\ \bibinfo {author} {\bibfnamefont {S.~R.}\ \bibnamefont
  {White}},\ }\bibfield  {title} {\bibinfo {title} {Finite-temperature density
  matrix renormalization using an enlarged {Hilbert} space},\ }\href
  {https://doi.org/10.1103/PhysRevB.72.220401} {\bibfield  {journal} {\bibinfo
  {journal} {Phys. Rev. B}\ }\textbf {\bibinfo {volume} {72}},\ \bibinfo
  {pages} {220401(R)} (\bibinfo {year} {2005})}\BibitemShut {NoStop}%
\bibitem [{\citenamefont {De~las Cuevas}\ \emph {et~al.}(2013)\citenamefont
  {De~las Cuevas}, \citenamefont {Schuch}, \citenamefont
  {P{\'e}rez-Garc{\'i}a},\ and\ \citenamefont
  {Cirac}}]{delascuevas2013purifications}%
  \BibitemOpen
  \bibfield  {author} {\bibinfo {author} {\bibfnamefont {G.}~\bibnamefont
  {De~las Cuevas}}, \bibinfo {author} {\bibfnamefont {N.}~\bibnamefont
  {Schuch}}, \bibinfo {author} {\bibfnamefont {D.}~\bibnamefont
  {P{\'e}rez-Garc{\'i}a}},\ and\ \bibinfo {author} {\bibfnamefont {J.~I.}\
  \bibnamefont {Cirac}},\ }\bibfield  {title} {\bibinfo {title} {Purifications
  of multipartite states: Limitations and constructive methods},\ }\href
  {https://doi.org/10.1088/1367-2630/15/12/123021} {\bibfield  {journal}
  {\bibinfo  {journal} {New J. Phys.}\ }\textbf {\bibinfo {volume} {15}},\
  \bibinfo {pages} {123021} (\bibinfo {year} {2013})}\BibitemShut {NoStop}%
\bibitem [{\citenamefont {Werner}\ \emph {et~al.}(2016)\citenamefont {Werner},
  \citenamefont {Jaschke}, \citenamefont {Silvi}, \citenamefont {Kliesch},
  \citenamefont {Calarco}, \citenamefont {Eisert},\ and\ \citenamefont
  {Montangero}}]{werner2016positive}%
  \BibitemOpen
  \bibfield  {author} {\bibinfo {author} {\bibfnamefont {A.~H.}\ \bibnamefont
  {Werner}}, \bibinfo {author} {\bibfnamefont {D.}~\bibnamefont {Jaschke}},
  \bibinfo {author} {\bibfnamefont {P.}~\bibnamefont {Silvi}}, \bibinfo
  {author} {\bibfnamefont {M.}~\bibnamefont {Kliesch}}, \bibinfo {author}
  {\bibfnamefont {T.}~\bibnamefont {Calarco}}, \bibinfo {author} {\bibfnamefont
  {J.}~\bibnamefont {Eisert}},\ and\ \bibinfo {author} {\bibfnamefont
  {S.}~\bibnamefont {Montangero}},\ }\bibfield  {title} {\bibinfo {title}
  {Positive tensor network approach for simulating open quantum many-body
  systems},\ }\href {https://doi.org/10.1103/PhysRevLett.116.237201} {\bibfield
   {journal} {\bibinfo  {journal} {Phys. Rev. Lett.}\ }\textbf {\bibinfo
  {volume} {116}},\ \bibinfo {pages} {237201} (\bibinfo {year}
  {2016})}\BibitemShut {NoStop}%
\bibitem [{\citenamefont {De~las Cuevas}\ and\ \citenamefont
  {Netzer}(2020)}]{delascuevas2020mixed}%
  \BibitemOpen
  \bibfield  {author} {\bibinfo {author} {\bibfnamefont {G.}~\bibnamefont
  {De~las Cuevas}}\ and\ \bibinfo {author} {\bibfnamefont {T.}~\bibnamefont
  {Netzer}},\ }\bibfield  {title} {\bibinfo {title} {Mixed states in one
  spatial dimension: Decompositions and correspondence with nonnegative
  matrices},\ }\href {https://doi.org/10.1063/1.5127668} {\bibfield  {journal}
  {\bibinfo  {journal} {J. Math. Phys.}\ }\textbf {\bibinfo {volume} {61}},\
  \bibinfo {pages} {041901} (\bibinfo {year} {2020})}\BibitemShut {NoStop}%
\bibitem [{\citenamefont {Cheng}\ \emph {et~al.}(2021)\citenamefont {Cheng},
  \citenamefont {Cao}, \citenamefont {Zhang}, \citenamefont {Liu},
  \citenamefont {Hou}, \citenamefont {Xu},\ and\ \citenamefont
  {Zeng}}]{cheng2021noisy}%
  \BibitemOpen
  \bibfield  {author} {\bibinfo {author} {\bibfnamefont {S.}~\bibnamefont
  {Cheng}}, \bibinfo {author} {\bibfnamefont {C.}~\bibnamefont {Cao}}, \bibinfo
  {author} {\bibfnamefont {C.}~\bibnamefont {Zhang}}, \bibinfo {author}
  {\bibfnamefont {Y.}~\bibnamefont {Liu}}, \bibinfo {author} {\bibfnamefont
  {S.-Y.}\ \bibnamefont {Hou}}, \bibinfo {author} {\bibfnamefont
  {P.}~\bibnamefont {Xu}},\ and\ \bibinfo {author} {\bibfnamefont
  {B.}~\bibnamefont {Zeng}},\ }\bibfield  {title} {\bibinfo {title} {Simulating
  noisy quantum circuits with matrix product density operators},\ }\href
  {https://doi.org/10.1103/PhysRevResearch.3.023005} {\bibfield  {journal}
  {\bibinfo  {journal} {Phys. Rev. Res.}\ }\textbf {\bibinfo {volume} {3}},\
  \bibinfo {pages} {023005} (\bibinfo {year} {2021})}\BibitemShut {NoStop}%
\bibitem [{\citenamefont {Guo}\ and\ \citenamefont {Yang}(2024)}]{guo2024lpdo}%
  \BibitemOpen
  \bibfield  {author} {\bibinfo {author} {\bibfnamefont {Y.}~\bibnamefont
  {Guo}}\ and\ \bibinfo {author} {\bibfnamefont {S.}~\bibnamefont {Yang}},\
  }\bibfield  {title} {\bibinfo {title} {Locally purified density operators for
  noisy quantum circuits},\ }\href
  {https://doi.org/10.1088/0256-307X/41/12/120302} {\bibfield  {journal}
  {\bibinfo  {journal} {Chin. Phys. Lett.}\ }\textbf {\bibinfo {volume} {41}},\
  \bibinfo {pages} {120302} (\bibinfo {year} {2024})}\BibitemShut {NoStop}%
\bibitem [{\citenamefont {M{\"u}ller}\ \emph {et~al.}(2024)\citenamefont
  {M{\"u}ller}, \citenamefont {Ayral},\ and\ \citenamefont
  {Bertrand}}]{muller2024compression}%
  \BibitemOpen
  \bibfield  {author} {\bibinfo {author} {\bibfnamefont {A.}~\bibnamefont
  {M{\"u}ller}}, \bibinfo {author} {\bibfnamefont {T.}~\bibnamefont {Ayral}},\
  and\ \bibinfo {author} {\bibfnamefont {C.}~\bibnamefont {Bertrand}},\
  }\href@noop {} {\bibinfo {title} {Enabling large-depth simulation of noisy
  quantum circuits with positive tensor networks}} (\bibinfo {year} {2024}),\
  \Eprint {https://arxiv.org/abs/2403.00152} {arXiv:2403.00152 [quant-ph]}
  \BibitemShut {NoStop}%
\bibitem [{\citenamefont {Godinez-Ramirez}\ \emph {et~al.}(2025)\citenamefont
  {Godinez-Ramirez}, \citenamefont {Milbradt},\ and\ \citenamefont
  {Mendl}}]{godinez2025riemannian}%
  \BibitemOpen
  \bibfield  {author} {\bibinfo {author} {\bibfnamefont {E.}~\bibnamefont
  {Godinez-Ramirez}}, \bibinfo {author} {\bibfnamefont {R.~M.}\ \bibnamefont
  {Milbradt}},\ and\ \bibinfo {author} {\bibfnamefont {C.~B.}\ \bibnamefont
  {Mendl}},\ }\bibfield  {title} {\bibinfo {title} {{Riemannian} approach to
  the {Lindbladian} dynamics of a locally purified tensor network},\ }\href
  {https://doi.org/10.1103/kztw-ywxr} {\bibfield  {journal} {\bibinfo
  {journal} {Phys. Rev. A}\ }\textbf {\bibinfo {volume} {112}},\ \bibinfo
  {pages} {012224} (\bibinfo {year} {2025})}\BibitemShut {NoStop}%
\bibitem [{\citenamefont {Jamadagni}\ and\ \citenamefont
  {Dumitrescu}(2025)}]{jamadagni2025gauge}%
  \BibitemOpen
  \bibfield  {author} {\bibinfo {author} {\bibfnamefont {A.}~\bibnamefont
  {Jamadagni}}\ and\ \bibinfo {author} {\bibfnamefont {E.}~\bibnamefont
  {Dumitrescu}},\ }\bibfield  {title} {\bibinfo {title} {Gauge-fixing quantum
  density operators at scale},\ }\href {https://doi.org/10.1103/jxq6-k9ky}
  {\bibfield  {journal} {\bibinfo  {journal} {Phys. Rev. Res.}\ }\textbf
  {\bibinfo {volume} {7}},\ \bibinfo {pages} {023311} (\bibinfo {year}
  {2025})}\BibitemShut {NoStop}%
\bibitem [{\citenamefont {Hauschild}\ \emph {et~al.}(2018)\citenamefont
  {Hauschild}, \citenamefont {Leviatan}, \citenamefont {Bardarson},
  \citenamefont {Altman}, \citenamefont {Zaletel},\ and\ \citenamefont
  {Pollmann}}]{hauschild2018purifications}%
  \BibitemOpen
  \bibfield  {author} {\bibinfo {author} {\bibfnamefont {J.}~\bibnamefont
  {Hauschild}}, \bibinfo {author} {\bibfnamefont {E.}~\bibnamefont {Leviatan}},
  \bibinfo {author} {\bibfnamefont {J.~H.}\ \bibnamefont {Bardarson}}, \bibinfo
  {author} {\bibfnamefont {E.}~\bibnamefont {Altman}}, \bibinfo {author}
  {\bibfnamefont {M.~P.}\ \bibnamefont {Zaletel}},\ and\ \bibinfo {author}
  {\bibfnamefont {F.}~\bibnamefont {Pollmann}},\ }\bibfield  {title} {\bibinfo
  {title} {Finding purifications with minimal entanglement},\ }\href
  {https://doi.org/10.1103/PhysRevB.98.235163} {\bibfield  {journal} {\bibinfo
  {journal} {Phys. Rev. B}\ }\textbf {\bibinfo {volume} {98}},\ \bibinfo
  {pages} {235163} (\bibinfo {year} {2018})}\BibitemShut {NoStop}%
\bibitem [{\citenamefont {Gangapuram}\ and\ \citenamefont
  {Dumitrescu}(2026)}]{jamadagni2026pruning}%
  \BibitemOpen
  \bibfield  {author} {\bibinfo {author} {\bibfnamefont {A.~J.}\ \bibnamefont
  {Gangapuram}}\ and\ \bibinfo {author} {\bibfnamefont {E.}~\bibnamefont
  {Dumitrescu}},\ }\bibfield  {title} {\bibinfo {title} {Locally purified
  maximally mixed states at scale: Entanglement pruning and symmetries},\
  }\href {https://doi.org/10.1063/5.0317339} {\bibfield  {journal} {\bibinfo
  {journal} {J. Math. Phys.}\ }\textbf {\bibinfo {volume} {67}},\ \bibinfo
  {pages} {072201} (\bibinfo {year} {2026})}\BibitemShut {NoStop}%
\bibitem [{\citenamefont {Cirac}\ \emph {et~al.}(2017)\citenamefont {Cirac},
  \citenamefont {P{\'e}rez-Garc{\'i}a}, \citenamefont {Schuch},\ and\
  \citenamefont {Verstraete}}]{cirac2017mpu}%
  \BibitemOpen
  \bibfield  {author} {\bibinfo {author} {\bibfnamefont {J.~I.}\ \bibnamefont
  {Cirac}}, \bibinfo {author} {\bibfnamefont {D.}~\bibnamefont
  {P{\'e}rez-Garc{\'i}a}}, \bibinfo {author} {\bibfnamefont {N.}~\bibnamefont
  {Schuch}},\ and\ \bibinfo {author} {\bibfnamefont {F.}~\bibnamefont
  {Verstraete}},\ }\bibfield  {title} {\bibinfo {title} {Matrix product
  unitaries: Structure, symmetries, and topological invariants},\ }\href
  {https://doi.org/10.1088/1742-5468/aa7e55} {\bibfield  {journal} {\bibinfo
  {journal} {J. Stat. Mech.}\ }\textbf {\bibinfo {volume} {2017}},\ \bibinfo
  {pages} {083105} (\bibinfo {year} {2017})}\BibitemShut {NoStop}%
\bibitem [{\citenamefont {{\c{S}}ahino{\u{g}}lu}\ \emph
  {et~al.}(2018)\citenamefont {{\c{S}}ahino{\u{g}}lu}, \citenamefont {Shukla},
  \citenamefont {Bi},\ and\ \citenamefont {Chen}}]{sahinoglu2018mpu}%
  \BibitemOpen
  \bibfield  {author} {\bibinfo {author} {\bibfnamefont {M.~B.}\ \bibnamefont
  {{\c{S}}ahino{\u{g}}lu}}, \bibinfo {author} {\bibfnamefont {S.~K.}\
  \bibnamefont {Shukla}}, \bibinfo {author} {\bibfnamefont {F.}~\bibnamefont
  {Bi}},\ and\ \bibinfo {author} {\bibfnamefont {X.}~\bibnamefont {Chen}},\
  }\bibfield  {title} {\bibinfo {title} {Matrix product representation of
  locality preserving unitaries},\ }\href
  {https://doi.org/10.1103/PhysRevB.98.245122} {\bibfield  {journal} {\bibinfo
  {journal} {Phys. Rev. B}\ }\textbf {\bibinfo {volume} {98}},\ \bibinfo
  {pages} {245122} (\bibinfo {year} {2018})}\BibitemShut {NoStop}%
\bibitem [{\citenamefont {Farrelly}(2020)}]{farrelly2020qca}%
  \BibitemOpen
  \bibfield  {author} {\bibinfo {author} {\bibfnamefont {T.}~\bibnamefont
  {Farrelly}},\ }\bibfield  {title} {\bibinfo {title} {A review of quantum
  cellular automata},\ }\href {https://doi.org/10.22331/q-2020-11-30-368}
  {\bibfield  {journal} {\bibinfo  {journal} {Quantum}\ }\textbf {\bibinfo
  {volume} {4}},\ \bibinfo {pages} {368} (\bibinfo {year} {2020})}\BibitemShut
  {NoStop}%
\bibitem [{\citenamefont {Hauru}\ \emph {et~al.}(2021)\citenamefont {Hauru},
  \citenamefont {Van~Damme},\ and\ \citenamefont
  {Haegeman}}]{hauru2021riemannian}%
  \BibitemOpen
  \bibfield  {author} {\bibinfo {author} {\bibfnamefont {M.}~\bibnamefont
  {Hauru}}, \bibinfo {author} {\bibfnamefont {M.}~\bibnamefont {Van~Damme}},\
  and\ \bibinfo {author} {\bibfnamefont {J.}~\bibnamefont {Haegeman}},\
  }\bibfield  {title} {\bibinfo {title} {{Riemannian} optimization of isometric
  tensor networks},\ }\href {https://doi.org/10.21468/SciPostPhys.10.2.040}
  {\bibfield  {journal} {\bibinfo  {journal} {SciPost Phys.}\ }\textbf
  {\bibinfo {volume} {10}},\ \bibinfo {pages} {040} (\bibinfo {year}
  {2021})}\BibitemShut {NoStop}%
\bibitem [{\citenamefont {Styliaris}\ \emph {et~al.}(2025)\citenamefont
  {Styliaris}, \citenamefont {Trivedi}, \citenamefont {P{\'e}rez-Garc{\'i}a},\
  and\ \citenamefont {Cirac}}]{styliaris2025mpu}%
  \BibitemOpen
  \bibfield  {author} {\bibinfo {author} {\bibfnamefont {G.}~\bibnamefont
  {Styliaris}}, \bibinfo {author} {\bibfnamefont {R.}~\bibnamefont {Trivedi}},
  \bibinfo {author} {\bibfnamefont {D.}~\bibnamefont {P{\'e}rez-Garc{\'i}a}},\
  and\ \bibinfo {author} {\bibfnamefont {J.~I.}\ \bibnamefont {Cirac}},\
  }\bibfield  {title} {\bibinfo {title} {Matrix-product unitaries: Beyond
  quantum cellular automata},\ }\href
  {https://doi.org/10.22331/q-2025-02-25-1645} {\bibfield  {journal} {\bibinfo
  {journal} {Quantum}\ }\textbf {\bibinfo {volume} {9}},\ \bibinfo {pages}
  {1645} (\bibinfo {year} {2025})}\BibitemShut {NoStop}%
\bibitem [{\citenamefont {Hauru}\ and\ \citenamefont
  {Vidal}(2018)}]{hauru2018uhlmann}%
  \BibitemOpen
  \bibfield  {author} {\bibinfo {author} {\bibfnamefont {M.}~\bibnamefont
  {Hauru}}\ and\ \bibinfo {author} {\bibfnamefont {G.}~\bibnamefont {Vidal}},\
  }\bibfield  {title} {\bibinfo {title} {{Uhlmann} fidelities from tensor
  networks},\ }\href {https://doi.org/10.1103/PhysRevA.98.042316} {\bibfield
  {journal} {\bibinfo  {journal} {Phys. Rev. A}\ }\textbf {\bibinfo {volume}
  {98}},\ \bibinfo {pages} {042316} (\bibinfo {year} {2018})}\BibitemShut
  {NoStop}%
\bibitem [{\citenamefont {Higham}(1986)}]{higham1986polar}%
  \BibitemOpen
  \bibfield  {author} {\bibinfo {author} {\bibfnamefont {N.~J.}\ \bibnamefont
  {Higham}},\ }\bibfield  {title} {\bibinfo {title} {Computing the polar
  decomposition---with applications},\ }\href {https://doi.org/10.1137/0907079}
  {\bibfield  {journal} {\bibinfo  {journal} {SIAM J. Sci. Stat. Comput.}\
  }\textbf {\bibinfo {volume} {7}},\ \bibinfo {pages} {1160} (\bibinfo {year}
  {1986})}\BibitemShut {NoStop}%
\bibitem [{\citenamefont {Evenbly}\ and\ \citenamefont
  {Vidal}(2009)}]{evenbly2009algorithms}%
  \BibitemOpen
  \bibfield  {author} {\bibinfo {author} {\bibfnamefont {G.}~\bibnamefont
  {Evenbly}}\ and\ \bibinfo {author} {\bibfnamefont {G.}~\bibnamefont
  {Vidal}},\ }\bibfield  {title} {\bibinfo {title} {Algorithms for entanglement
  renormalization},\ }\href {https://doi.org/10.1103/PhysRevB.79.144108}
  {\bibfield  {journal} {\bibinfo  {journal} {Phys. Rev. B}\ }\textbf {\bibinfo
  {volume} {79}},\ \bibinfo {pages} {144108} (\bibinfo {year}
  {2009})}\BibitemShut {NoStop}%
\bibitem [{\citenamefont {Oseledets}\ \emph {et~al.}(2023)\citenamefont
  {Oseledets}, \citenamefont {Rakhuba},\ and\ \citenamefont
  {Uschmajew}}]{oseledets2023overrelaxation}%
  \BibitemOpen
  \bibfield  {author} {\bibinfo {author} {\bibfnamefont {I.}~\bibnamefont
  {Oseledets}}, \bibinfo {author} {\bibfnamefont {M.}~\bibnamefont {Rakhuba}},\
  and\ \bibinfo {author} {\bibfnamefont {A.}~\bibnamefont {Uschmajew}},\
  }\bibfield  {title} {\bibinfo {title} {Local convergence of alternating
  low-rank optimization methods with overrelaxation},\ }\href
  {https://doi.org/10.1002/nla.2459} {\bibfield  {journal} {\bibinfo  {journal}
  {Numer. Linear Algebra Appl.}\ }\textbf {\bibinfo {volume} {30}},\ \bibinfo
  {pages} {e2459} (\bibinfo {year} {2023})}\BibitemShut {NoStop}%
\bibitem [{\citenamefont {Roy}\ \emph {et~al.}(2020)\citenamefont {Roy},
  \citenamefont {Chalker}, \citenamefont {Gornyi},\ and\ \citenamefont
  {Gefen}}]{roy2020steering}%
  \BibitemOpen
  \bibfield  {author} {\bibinfo {author} {\bibfnamefont {S.}~\bibnamefont
  {Roy}}, \bibinfo {author} {\bibfnamefont {J.~T.}\ \bibnamefont {Chalker}},
  \bibinfo {author} {\bibfnamefont {I.~V.}\ \bibnamefont {Gornyi}},\ and\
  \bibinfo {author} {\bibfnamefont {Y.}~\bibnamefont {Gefen}},\ }\bibfield
  {title} {\bibinfo {title} {Measurement-induced steering of quantum systems},\
  }\href {https://doi.org/10.1103/PhysRevResearch.2.033347} {\bibfield
  {journal} {\bibinfo  {journal} {Phys. Rev. Res.}\ }\textbf {\bibinfo {volume}
  {2}},\ \bibinfo {pages} {033347} (\bibinfo {year} {2020})}\BibitemShut
  {NoStop}%
\bibitem [{\citenamefont {Corboz}\ and\ \citenamefont
  {Vidal}(2009)}]{corboz2009fermionic}%
  \BibitemOpen
  \bibfield  {author} {\bibinfo {author} {\bibfnamefont {P.}~\bibnamefont
  {Corboz}}\ and\ \bibinfo {author} {\bibfnamefont {G.}~\bibnamefont {Vidal}},\
  }\bibfield  {title} {\bibinfo {title} {Fermionic multiscale entanglement
  renormalization ansatz},\ }\href {https://doi.org/10.1103/PhysRevB.80.165129}
  {\bibfield  {journal} {\bibinfo  {journal} {Phys. Rev. B}\ }\textbf {\bibinfo
  {volume} {80}},\ \bibinfo {pages} {165129} (\bibinfo {year}
  {2009})}\BibitemShut {NoStop}%
\bibitem [{\citenamefont {Barthel}\ \emph {et~al.}(2009)\citenamefont
  {Barthel}, \citenamefont {Pineda},\ and\ \citenamefont
  {Eisert}}]{barthel2009fermionic}%
  \BibitemOpen
  \bibfield  {author} {\bibinfo {author} {\bibfnamefont {T.}~\bibnamefont
  {Barthel}}, \bibinfo {author} {\bibfnamefont {C.}~\bibnamefont {Pineda}},\
  and\ \bibinfo {author} {\bibfnamefont {J.}~\bibnamefont {Eisert}},\
  }\bibfield  {title} {\bibinfo {title} {Contraction of fermionic operator
  circuits and the simulation of strongly correlated fermions},\ }\href
  {https://doi.org/10.1103/PhysRevA.80.042333} {\bibfield  {journal} {\bibinfo
  {journal} {Phys. Rev. A}\ }\textbf {\bibinfo {volume} {80}},\ \bibinfo
  {pages} {042333} (\bibinfo {year} {2009})}\BibitemShut {NoStop}%
\bibitem [{\citenamefont {Bultinck}\ \emph {et~al.}(2017)\citenamefont
  {Bultinck}, \citenamefont {Williamson}, \citenamefont {Haegeman},\ and\
  \citenamefont {Verstraete}}]{bultinck2017fermionic}%
  \BibitemOpen
  \bibfield  {author} {\bibinfo {author} {\bibfnamefont {N.}~\bibnamefont
  {Bultinck}}, \bibinfo {author} {\bibfnamefont {D.~J.}\ \bibnamefont
  {Williamson}}, \bibinfo {author} {\bibfnamefont {J.}~\bibnamefont
  {Haegeman}},\ and\ \bibinfo {author} {\bibfnamefont {F.}~\bibnamefont
  {Verstraete}},\ }\bibfield  {title} {\bibinfo {title} {Fermionic matrix
  product states and one-dimensional topological phases},\ }\href
  {https://doi.org/10.1103/PhysRevB.95.075108} {\bibfield  {journal} {\bibinfo
  {journal} {Phys. Rev. B}\ }\textbf {\bibinfo {volume} {95}},\ \bibinfo
  {pages} {075108} (\bibinfo {year} {2017})}\BibitemShut {NoStop}%
\bibitem [{\citenamefont {Szalay}\ \emph {et~al.}(2021)\citenamefont {Szalay},
  \citenamefont {Zimbor{\'a}s}, \citenamefont {M{\'a}t{\'e}}, \citenamefont
  {Barcza}, \citenamefont {Schilling},\ and\ \citenamefont
  {Legeza}}]{szalay2021fermionic}%
  \BibitemOpen
  \bibfield  {author} {\bibinfo {author} {\bibfnamefont {S.}~\bibnamefont
  {Szalay}}, \bibinfo {author} {\bibfnamefont {Z.}~\bibnamefont
  {Zimbor{\'a}s}}, \bibinfo {author} {\bibfnamefont {M.}~\bibnamefont
  {M{\'a}t{\'e}}}, \bibinfo {author} {\bibfnamefont {G.}~\bibnamefont
  {Barcza}}, \bibinfo {author} {\bibfnamefont {C.}~\bibnamefont {Schilling}},\
  and\ \bibinfo {author} {\bibfnamefont {{\"O}.}~\bibnamefont {Legeza}},\
  }\bibfield  {title} {\bibinfo {title} {Fermionic systems for quantum
  information people},\ }\href {https://doi.org/10.1088/1751-8121/ac0646}
  {\bibfield  {journal} {\bibinfo  {journal} {J. Phys. A: Math. Theor.}\
  }\textbf {\bibinfo {volume} {54}},\ \bibinfo {pages} {393001} (\bibinfo
  {year} {2021})}\BibitemShut {NoStop}%
\bibitem [{\citenamefont {Bravyi}(2005)}]{bravyi2005gaussian}%
  \BibitemOpen
  \bibfield  {author} {\bibinfo {author} {\bibfnamefont {S.}~\bibnamefont
  {Bravyi}},\ }\bibfield  {title} {\bibinfo {title} {{Lagrangian}
  representation for fermionic linear optics},\ }\href
  {https://doi.org/10.26421/QIC5.3-3} {\bibfield  {journal} {\bibinfo
  {journal} {Quantum Inf. Comput.}\ }\textbf {\bibinfo {volume} {5}},\ \bibinfo
  {pages} {216} (\bibinfo {year} {2005})}\BibitemShut {NoStop}%
\bibitem [{\citenamefont {Bravyi}\ and\ \citenamefont
  {K{\"o}nig}(2012)}]{bravyi2012dissipative}%
  \BibitemOpen
  \bibfield  {author} {\bibinfo {author} {\bibfnamefont {S.}~\bibnamefont
  {Bravyi}}\ and\ \bibinfo {author} {\bibfnamefont {R.}~\bibnamefont
  {K{\"o}nig}},\ }\bibfield  {title} {\bibinfo {title} {Classical simulation of
  dissipative fermionic linear optics},\ }\href
  {https://doi.org/10.26421/QIC12.11-12-2} {\bibfield  {journal} {\bibinfo
  {journal} {Quantum Inf. Comput.}\ }\textbf {\bibinfo {volume} {12}},\
  \bibinfo {pages} {925} (\bibinfo {year} {2012})}\BibitemShut {NoStop}%
\bibitem [{\citenamefont {Campbell}(2015)}]{campbell2015majorana}%
  \BibitemOpen
  \bibfield  {author} {\bibinfo {author} {\bibfnamefont {E.~T.}\ \bibnamefont
  {Campbell}},\ }\bibfield  {title} {\bibinfo {title} {Decoherence in open
  {Majorana} systems},\ }in\ \href
  {https://doi.org/10.4230/LIPIcs.TQC.2015.111} {\emph {\bibinfo {booktitle}
  {10th Conference on the Theory of Quantum Computation, Communication and
  Cryptography (TQC 2015)}}},\ \bibinfo {series} {Leibniz International
  Proceedings in Informatics (LIPIcs)}, Vol.~\bibinfo {volume} {44},\ \bibinfo
  {editor} {edited by\ \bibinfo {editor} {\bibfnamefont {S.}~\bibnamefont
  {Beigi}}\ and\ \bibinfo {editor} {\bibfnamefont {R.}~\bibnamefont
  {K{\"o}nig}}}\ (\bibinfo  {publisher} {Schloss Dagstuhl--Leibniz-Zentrum
  f{\"u}r Informatik},\ \bibinfo {address} {Dagstuhl, Germany},\ \bibinfo
  {year} {2015})\ pp.\ \bibinfo {pages} {111--126}\BibitemShut {NoStop}%
\bibitem [{\citenamefont {Swingle}\ and\ \citenamefont
  {Wang}(2019)}]{swingle2019recovery}%
  \BibitemOpen
  \bibfield  {author} {\bibinfo {author} {\bibfnamefont {B.}~\bibnamefont
  {Swingle}}\ and\ \bibinfo {author} {\bibfnamefont {Y.}~\bibnamefont {Wang}},\
  }\bibfield  {title} {\bibinfo {title} {Recovery map for fermionic {Gaussian}
  channels},\ }\href {https://doi.org/10.1063/1.5093326} {\bibfield  {journal}
  {\bibinfo  {journal} {J. Math. Phys.}\ }\textbf {\bibinfo {volume} {60}},\
  \bibinfo {pages} {072202} (\bibinfo {year} {2019})}\BibitemShut {NoStop}%
\bibitem [{\citenamefont {Gray}(2018)}]{gray2018quimb}%
  \BibitemOpen
  \bibfield  {author} {\bibinfo {author} {\bibfnamefont {J.}~\bibnamefont
  {Gray}},\ }\bibfield  {title} {\bibinfo {title} {{quimb}: A python package
  for quantum information and many-body calculations},\ }\href
  {https://doi.org/10.21105/joss.00819} {\bibfield  {journal} {\bibinfo
  {journal} {J. Open Source Softw.}\ }\textbf {\bibinfo {volume} {3}},\
  \bibinfo {pages} {819} (\bibinfo {year} {2018})}\BibitemShut {NoStop}%
\bibitem [{\citenamefont {Milbradt}\ \emph {et~al.}(2026)\citenamefont
  {Milbradt}, \citenamefont {Sun}, \citenamefont {Mendl}, \citenamefont
  {Gray},\ and\ \citenamefont {Chan}}]{milbradt2026sdc}%
  \BibitemOpen
  \bibfield  {author} {\bibinfo {author} {\bibfnamefont {R.~M.}\ \bibnamefont
  {Milbradt}}, \bibinfo {author} {\bibfnamefont {S.}~\bibnamefont {Sun}},
  \bibinfo {author} {\bibfnamefont {C.~B.}\ \bibnamefont {Mendl}}, \bibinfo
  {author} {\bibfnamefont {J.}~\bibnamefont {Gray}},\ and\ \bibinfo {author}
  {\bibfnamefont {G.~K.-L.}\ \bibnamefont {Chan}},\ }\href@noop {} {\bibinfo
  {title} {Efficient application of tensor network operators to tensor network
  states through successive deterministic compression}} (\bibinfo {year}
  {2026}),\ \Eprint {https://arxiv.org/abs/2601.19650} {arXiv:2601.19650
  [quant-ph]} \BibitemShut {NoStop}%
\bibitem [{\citenamefont {White}(1992)}]{white1992dmrg}%
  \BibitemOpen
  \bibfield  {author} {\bibinfo {author} {\bibfnamefont {S.~R.}\ \bibnamefont
  {White}},\ }\bibfield  {title} {\bibinfo {title} {Density matrix formulation
  for quantum renormalization groups},\ }\href
  {https://doi.org/10.1103/PhysRevLett.69.2863} {\bibfield  {journal} {\bibinfo
   {journal} {Phys. Rev. Lett.}\ }\textbf {\bibinfo {volume} {69}},\ \bibinfo
  {pages} {2863} (\bibinfo {year} {1992})}\BibitemShut {NoStop}%
\bibitem [{\citenamefont {Ba{\~n}uls}\ \emph {et~al.}(2011)\citenamefont
  {Ba{\~n}uls}, \citenamefont {Cirac},\ and\ \citenamefont
  {Hastings}}]{banuls2011thermalization}%
  \BibitemOpen
  \bibfield  {author} {\bibinfo {author} {\bibfnamefont {M.~C.}\ \bibnamefont
  {Ba{\~n}uls}}, \bibinfo {author} {\bibfnamefont {J.~I.}\ \bibnamefont
  {Cirac}},\ and\ \bibinfo {author} {\bibfnamefont {M.~B.}\ \bibnamefont
  {Hastings}},\ }\bibfield  {title} {\bibinfo {title} {Strong and weak
  thermalization of infinite nonintegrable quantum systems},\ }\href
  {https://doi.org/10.1103/PhysRevLett.106.050405} {\bibfield  {journal}
  {\bibinfo  {journal} {Phys. Rev. Lett.}\ }\textbf {\bibinfo {volume} {106}},\
  \bibinfo {pages} {050405} (\bibinfo {year} {2011})}\BibitemShut {NoStop}%
\bibitem [{\citenamefont {Karrasch}\ \emph {et~al.}(2012)\citenamefont
  {Karrasch}, \citenamefont {Bardarson},\ and\ \citenamefont
  {Moore}}]{karrasch2012disentangler}%
  \BibitemOpen
  \bibfield  {author} {\bibinfo {author} {\bibfnamefont {C.}~\bibnamefont
  {Karrasch}}, \bibinfo {author} {\bibfnamefont {J.~H.}\ \bibnamefont
  {Bardarson}},\ and\ \bibinfo {author} {\bibfnamefont {J.~E.}\ \bibnamefont
  {Moore}},\ }\bibfield  {title} {\bibinfo {title} {Finite-temperature
  dynamical density matrix renormalization group and the {Drude} weight of
  spin-1/2 chains},\ }\href {https://doi.org/10.1103/PhysRevLett.108.227206}
  {\bibfield  {journal} {\bibinfo  {journal} {Phys. Rev. Lett.}\ }\textbf
  {\bibinfo {volume} {108}},\ \bibinfo {pages} {227206} (\bibinfo {year}
  {2012})}\BibitemShut {NoStop}%
\bibitem [{\citenamefont {Barthel}(2013)}]{barthel2013thermal}%
  \BibitemOpen
  \bibfield  {author} {\bibinfo {author} {\bibfnamefont {T.}~\bibnamefont
  {Barthel}},\ }\bibfield  {title} {\bibinfo {title} {Precise evaluation of
  thermal response functions by optimized density matrix renormalization group
  schemes},\ }\href {https://doi.org/10.1088/1367-2630/15/7/073010} {\bibfield
  {journal} {\bibinfo  {journal} {New J. Phys.}\ }\textbf {\bibinfo {volume}
  {15}},\ \bibinfo {pages} {073010} (\bibinfo {year} {2013})}\BibitemShut
  {NoStop}%
\bibitem [{\citenamefont {Vidal}(2004)}]{vidal2004tebd}%
  \BibitemOpen
  \bibfield  {author} {\bibinfo {author} {\bibfnamefont {G.}~\bibnamefont
  {Vidal}},\ }\bibfield  {title} {\bibinfo {title} {Efficient simulation of
  one-dimensional quantum many-body systems},\ }\href
  {https://doi.org/10.1103/PhysRevLett.93.040502} {\bibfield  {journal}
  {\bibinfo  {journal} {Phys. Rev. Lett.}\ }\textbf {\bibinfo {volume} {93}},\
  \bibinfo {pages} {040502} (\bibinfo {year} {2004})}\BibitemShut {NoStop}%
\bibitem [{\citenamefont {Li}\ \emph {et~al.}(2026)\citenamefont {Li},
  \citenamefont {Yang},\ and\ \citenamefont {Lin}}]{li2026phasedecision}%
  \BibitemOpen
  \bibfield  {author} {\bibinfo {author} {\bibfnamefont {H.-E.}\ \bibnamefont
  {Li}}, \bibinfo {author} {\bibfnamefont {Y.}~\bibnamefont {Yang}},\ and\
  \bibinfo {author} {\bibfnamefont {L.}~\bibnamefont {Lin}},\ }\href@noop {}
  {\bibinfo {title} {Dissipative phase decision without ground-state
  preparation}} (\bibinfo {year} {2026}),\ \Eprint
  {https://arxiv.org/abs/2606.28750} {arXiv:2606.28750 [quant-ph]} \BibitemShut
  {NoStop}%
\bibitem [{\citenamefont {Watrous}(2018)}]{watrous2018theory}%
  \BibitemOpen
  \bibfield  {author} {\bibinfo {author} {\bibfnamefont {J.}~\bibnamefont
  {Watrous}},\ }\href {https://doi.org/10.1017/9781316848142} {\emph {\bibinfo
  {title} {The Theory of Quantum Information}}}\ (\bibinfo  {publisher}
  {Cambridge University Press},\ \bibinfo {address} {Cambridge},\ \bibinfo
  {year} {2018})\BibitemShut {NoStop}%
\bibitem [{lpd(2026)}]{lpdo_code}%
  \BibitemOpen
  \href@noop {} {\bibinfo {title} {{Gauged} optimization of locally purified
  density operators}},\ \bibinfo {howpublished} {GitHub repository,
  \url{https://github.com/ylyang-phy/GOLDEN}} (\bibinfo {year}
  {2026})\BibitemShut {NoStop}%
\end{thebibliography}%
\end{document}